\documentclass[twoside,11pt]{article}

\usepackage{blindtext}

\usepackage[preprint]{jmlr2e}

\usepackage[utf8]{inputenc}
\usepackage[T1]{fontenc}
\usepackage{lmodern}
\usepackage{amsmath}
\usepackage{color}
\usepackage{bm}
\usepackage{dsfont}
\usepackage{hyperref}
\usepackage{setspace}
\usepackage{booktabs}

\newcommand{\eps}{{\varepsilon}}
\renewcommand{\phi}{\varphi}
\newcommand{\R}{\mathbb{R}}
\newcommand{\Z}{\mathbb{Z}}
\newcommand{\N}{\mathbb{N}}
\newcommand{\pr}{\mathbb{P}}       
\newcommand{\ex}{\mathbb{E}}       
\newcommand{\var}{\textnormal{Var}} 
\newcommand{\cov}{\textnormal{Cov}}

\newcommand{\Cc}{\mathcal{C}}

\newcommand{\Ec}{\mathcal{E}}
\newcommand{\Fc}{\mathcal{F}}

\newcommand{\Oc}{\mathcal{O}}
\newcommand{\Pc}{\mathcal{P}}
\newcommand{\Tc}{\mathcal{T}}

\newcommand{\Wc}{\mathcal{W}}

\newcommand{\diff}{{\,\mathrm{d}}}

\newcommand{\convp}{\stackrel{\pr}{\longrightarrow}} 
\newcommand{\id}{\mathds{1}}

\DeclareMathOperator*{\argmin}{argmin} 
 
\DeclareMathOperator*{\sgn}{sgn}
\DeclareMathOperator*{\dist}{dist}

\newtheorem{assumption}{Assumption}

\jmlrheading{24}{2026}{1-\pageref{LastPage}}{03/26}{-}{}{Florian Heinrichs}

\ShortHeadings{Sequential Detection of Stable Intervals and Relevant Changes}{Heinrichs}
\firstpageno{1}

\begin{document}
	
\title{Sequential Detection of Stable Intervals and Relevant Changes in Nonstationary Time Series}

\author{\name Florian Heinrichs \email f.heinrichs@fh-aachen.de \\
	\addr FH Aachen\\
	Heinrich-Mußmann-Straße 1\\
	52428 Jülich, Germany}

\editor{-}

\maketitle

\begin{abstract}%
	Many processes are unstable initially, such as a chemical plant during start-up or a learning algorithm during training. Two questions arise online: Has the process become stable? And if so, has it changed relevantly since then? Classical sequential change detection addresses the second question, but assumes a stable initial period.	
	
	For locally stationary time series, we develop sequential tests that detect the first stable interval, a period of prescribed length during which the mean, or its slope, stays within a tolerance band, and then monitor for relevant changes. Stability forms the alternative of relevant hypotheses, such that the stable reference period is certified rather than assumed. False certifications and false alarms are controlled asymptotically over all looks at the data, and the tests are consistent. Since false certifications hinge on a bounded number of points, critical values are explicit and do not grow with the sample size. A localized version only checks the signal near the tolerance.
	
	Simulations confirm the error control, unless a short stable period ends with a steep change. In an application to batch distillation, the localized procedure certifies stability earlier than the operators in most experiments and then detects relevant changes.
\end{abstract}



\maketitle 

\section{Introduction} \label{sec:intro}

Many processes are unstable initially and become stable only after a transient phase. In a chemical plant, for instance, production starts only after the temperatures have stabilized \citep[see, e.\,g.,][]{arweiler2026}, the training of a learning algorithm can be stopped once the validation loss has reached a plateau \citep{prechelt1998}, and the blood pressure of a patient has to stabilize after the induction of anesthesia. Two questions arise while the data are still being collected. Has the process become stable? And if so, has it changed relevantly since then, for instance because the training becomes unstable or the blood pressure drops? Answering the first question too early leads to poor decisions, whereas answering it too late wastes time and resources. In practice, such decisions are often based on visual inspection or on fixed waiting times, which do not control the risk of a premature decision.

We study these questions in the additive model $X_{i,n}=\mu(i/n)+\eps_{i,n}$, $i=1,\dots,n$, with a smooth mean function $\mu$ and dependent, locally stationary errors $\eps$ \citep{dahlhaus1996, zhou2009}, where the observations arrive sequentially and their maximal number $n$ is fixed in advance. Stability is measured by a signal $d$, such as the deviation of $\mu$ from a reference level or the derivative $\mu'$. Following \cite{stableinterval_main}, a stable interval is an interval of length $\delta$ on which $|d|<\Delta$, where the minimal duration $\delta$ and the tolerance $\Delta>0$ are specified in the units of the application. Such an interval has been completed by time $u\in[0,1]$ if and only if
\begin{equation*}
	d_\infty(u)=\inf_{t\in[0,u-\delta]}\,\sup_{s\in[t,t+\delta]}|d(s)|<\Delta,
\end{equation*}
and we test $H_0^{(u)}: d_\infty(u)\ge\Delta$ against $H_1^{(u)}: d_\infty(u)<\Delta$. Local stationarity is essential for formulating these hypotheses, since it allows the process to change gradually, whereas piecewise stationary models would assume the stable segments that we aim to detect.

Stability thus forms the alternative, which requires the tolerance $\Delta$. Without it, the alternative would be empty, $d_\infty(u)<0$, or would consist of exactly stable signals, $d_\infty(u)=0$, which cannot be distinguished from arbitrarily small deviations, such that every test with level $\alpha$ has power at most $\alpha$ against them. Placing stability in the null hypothesis, as tests for changes do, is no remedy, since a nonrejection is no evidence of stability \citep{csorgo1997, aue2013}. Relevant hypotheses \citep{dette2016}, which are closely related to equivalence tests \citep{wellek2010} and their sequential versions \citep{jennison1993}, resolve this dilemma. A rejection of $H_0^{(u)}$ certifies a stable interval with a controlled probability of error. Once a stable interval has been certified, the monitoring task switches to relevant changes, that is, to deviations of the signal by more than a change tolerance $\Delta_c$ that persist for a minimal duration $\delta_c$.

Existing methods do not answer the two questions raised above with statistical guarantees. Steady-state detection in process engineering addresses the first question, but assumes independent errors or comes without theoretical guarantees \citep{cao1995, kelly2013}. Sequential change point detection addresses the second question \citep{page1954, chu1996, horvath2004, aue2024}, but assumes a stable reference period, typically a historical sample without changes. The latter is established in statistical process control in a retrospective Phase~I analysis \citep{montgomery2009}. In our applications, no such period is known in advance. It has to be found in the same data stream, possibly after an unstable initial phase. Tests for locally stationary processes ask whether the mean function changes, possibly by a relevant amount \citep{vogt2015, dette2019, bucher2021, heinrichs2021, mies2023}. Since the process is known to be unstable initially, any reasonable test of this kind rejects. Finally, \cite{stableinterval_main} introduced the stable-interval problem with a retrospective test. Its calibration depends on the extremal set, where $d_\infty(1)$ is attained, and on the set where the long-run variance is maximal. Both sets are determined by the whole trajectory, such that the test cannot be adapted to sequential monitoring, and repeating it whenever new data arrive would inflate its level.

\begin{figure}[t]
	\centering
	\includegraphics[width=\textwidth]{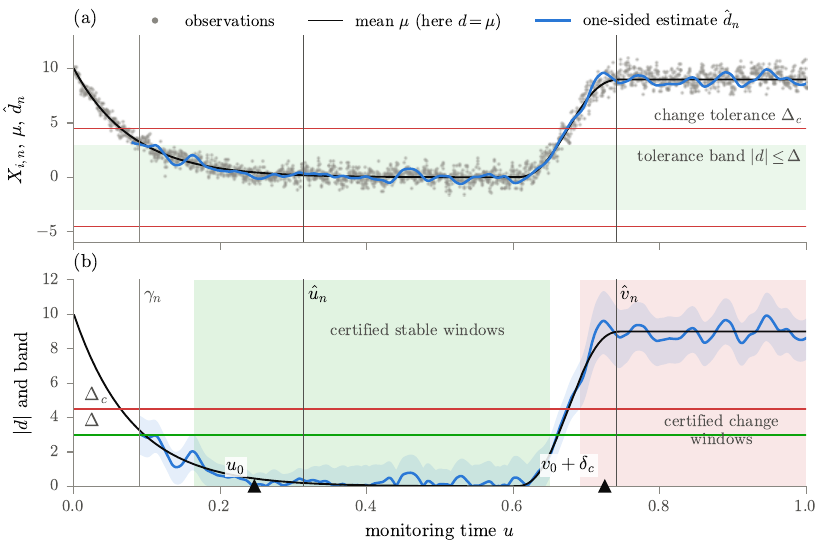}
	\caption{Monitoring a simulated time series. (a) Observations, mean function and one-sided estimate. (b) Confidence band for $|d|$, certified stable windows (green) and certified change windows (red). Certifications before the triangles would be false.}
	\label{fig:anatomy}
\end{figure}

In this paper, we develop sequential procedures that find the first stable interval, even if the process is unstable initially, and then switch to monitoring for relevant changes, with the certified interval as the reference. A window is certified as stable once an upper confidence band for $|d|$ stays below $\Delta$ on the whole window. Similarly, a relevant change is detected once a lower confidence band stays above $\Delta_c$ on a window of length $\delta_c$ (Figure~\ref{fig:anatomy}). Two ideas overcome the obstacles of the retrospective test. First, the signal is estimated by one-sided local polynomial estimators, such that each value is computed once, as soon as the corresponding observations are available, and never revised. Since $d_\infty(u)$ is nonincreasing in $u$ and the critical values are fixed before the corresponding observations are used, monitoring amounts to a single test that may be stopped early, and repeated looks at the data do not lead to a multiple testing problem. 
Second, instead of the extremal set and the maximal long-run variance, we use local studentization and calibrate the critical values at the boundary of the null hypothesis. False certifications can only occur where $|d|$ is close to $\Delta$, and, unlike the extremal set, this contact set is revealed from left to right. Since a false certification requires a large estimation error at every point of the window where $|d|\ge\Delta$, it suffices to control this error at a bounded number of points. This yields a conservative procedure with an explicit critical value that does not grow with the sample size, and a localized procedure that only checks the contact set. If the reference depends on the window, a Rice-type bound, which is additive over time, allows the localized procedure to spend the level along an exposure clock that measures the contact set revealed so far, similarly to $\alpha$-spending in group sequential designs \citep{lan1983}.

Our main results are the following.
\begin{itemize}
	\item \emph{Error control and consistency.} With asymptotic probability at least $1-\alpha$, every certified window is stable, whether or not a stable interval exists. If one exists, it is detected with probability tending to one and, under a mild condition, with vanishing delay (Theorems~\ref{thm:seq_conservative} and~\ref{thm:seq_spending}).
	
	\item \emph{Localized calibration.} The localized procedure only checks the signal where it is close to the tolerance, as monitoring reveals this region. For a fixed reference, it uses the same critical value and certifies every window that the conservative procedure certifies; otherwise, it spends the level along this region (Theorem~\ref{thm:seq_spending} and Proposition~\ref{prop:seq_local}).
	
	\item \emph{Joint guarantees.} Certified stable windows and change alarms are correct simultaneously with asymptotic probability at least $1-\alpha_s-\alpha_c$, irrespective of when monitoring switches between both tasks (Theorem~\ref{thm:seq_change}).
\end{itemize}
The procedures require neither a training sample nor knowledge of the long-run variance, and we provide default tuning parameters. In simulations, false certifications and false alarms remain below the nominal level, unless a short stable period ends with a change that is steep relative to the bandwidth. In an application to the start-up of a batch distillation column, the localized procedure certifies stability before the operators start production in most experiments and subsequently detects relevant changes.

Section~\ref{sec:method} develops the procedures, and Section~\ref{sec:empirical} presents the simulations and the application. Proofs and additional results are given in the appendix.


\section{Methodology} \label{sec:method}

\subsection{Model and Monitoring Problem} \label{subsec:seq_model}

Throughout, we consider a closed-end design. At most $n$ observations are collected, where $n$ is known in advance, for instance the maximal number of training epochs or the maximal duration of a recording. The observations $X_{1,n},X_{2,n},\dots$ arrive sequentially, and at monitoring time $u\in[0,1]$, the observations $X_{i,n}$, $i\le nu$, are available. The maximal number of observations fixes the time scale of the infill asymptotics, while the procedures may stop earlier.

We consider the triangular array
\begin{equation} \label{eq:seq_model}
	X_{i,n} = \mu(i/n) + \eps_{i,n}, \qquad i=1,\dots,n,
\end{equation}
with a deterministic mean function $\mu$ and centered, locally stationary errors in the sense of \cite{zhou2009}. More specifically, $\eps_{i,n}=H(i/n,\Fc_i)$, where $\Fc_i=(\eta_k)_{k\le i}$ for an i.i.d.\ innovation sequence $(\eta_k)_{k\in\Z}$, and $H:[0,1]\times\R^\infty\to\R$ is a measurable (possibly nonlinear) filter. Let $\Fc_i^*$ denote the coupled version of $\Fc_i$, where $\eta_0$ is replaced by an independent copy $\eta_0^*$. 
The physical dependence measure of $H$ is
\begin{equation*}
	\delta_4(H,i) = \sup_{t\in[0,1]} \ex\big[\{H(t,\Fc_i)-H(t,\Fc_i^*)\}^4\big]^{1/4}.
\end{equation*}

\begin{assumption}[Errors]\label{assump:seq_errors}
	The errors in \eqref{eq:seq_model} are centered and satisfy the following conditions.
	\begin{enumerate}
		\item[(i)] $\sup_{t\in[0,1]}\ex[H^4(t,\Fc_0)]<\infty$, and $\Theta_m=\sum_{i=m}^\infty\delta_4(H,i)=\Oc(m^{-\chi})$, as $m\to\infty$, for some $\chi>0$.
		\item[(ii)] The filter is Lipschitz continuous in $L^2$, i.\,e., 
		\begin{equation*}
			\sup_{0\le s<t\le1}\frac{\ex[\{H(t,\Fc_0)-H(s,\Fc_0)\}^2]^{1/2}}{|t-s|}<\infty.
		\end{equation*}
		\item[(iii)] The local long-run variance $\sigma^2(t)=\sum_{i\in\Z}\cov\big(H(t,\Fc_i),H(t,\Fc_0)\big)$ is Lipschitz continuous and bounded away from zero.
	\end{enumerate}
\end{assumption}

Assumption~\ref{assump:seq_errors} only requires a polynomial decay of the dependence. By Corollary~2 of \citet{wu2011}, applied with $p=4$, the partial sums of the errors can then be approximated by partial sums of independent Gaussian random variables with variances $\sigma^2(i/n)$, at the rate
\begin{equation*}
	\xi_n=n^{(1+\chi)/(1+4\chi)}(\log n)^{5\chi/(1+4\chi)},
\end{equation*}
see (P2) in Appendix~\ref{sec:proof}. \citet{bucher2021} assume a geometric decay of $\delta_4(H,i)$ and use the Gaussian approximation of \citet{zhou2013}, with rate $n^{1/4}\log^2n$. Their proof of (A.7), which we use in Appendix~\ref{sec:proof}, only relies on this approximation and remains valid under Assumption~\ref{assump:seq_errors}, with $\xi_n$ in place of $n^{1/4}\log^2n$.

Stability is described by a signal $d:[0,1]\to\R$. We consider two cases. In the \emph{level case}, $d=\mu-g$ for a reference function $g$, which may be known or has to be estimated, and stability means that $\mu$ remains close to $g$. In the \emph{derivative case}, $d=\mu'$, and stability means that $\mu$ is almost constant.

\begin{assumption}[Signal] \label{assump:seq_signal}
	The mean function $\mu$ is twice differentiable with Lipschitz continuous second derivative. In the level case, $g$ is Lipschitz continuous.
\end{assumption}

In particular, $d$ is Lipschitz continuous, and we denote its Lipschitz constant by $L_d$. Fix a minimal duration $\delta\in[0,1)$ and a tolerance $\Delta>0$, and define the moving-window deviation $M(t)=\sup_{s\in[t,t+\delta]}|d(s)|$, for $t\in[0,1-\delta]$. For $u\in[\delta,1]$, the minimax deviation up to time $u$ is
\begin{equation} \label{eq:seq_d_infty}
	d_\infty(u) = \inf_{t\in[0,u-\delta]} M(t),
\end{equation}
and we write $d_\infty=d_\infty(1)$. We have $d_\infty(u)<\Delta$ if and only if an interval of length $\delta$ on which $|d|<\Delta$ has been completed by time $u$. At time $u$, we consider the hypotheses
\begin{equation*}
	H_0^{(u)}: d_\infty(u)\ge\Delta \qquad\text{vs.}\qquad H_1^{(u)}: d_\infty(u)<\Delta.
\end{equation*}
Under $H_0^{(u)}$, no stable interval has been completed by time $u$, whereas under $H_1^{(u)}$, at least one has. Since the infimum in \eqref{eq:seq_d_infty} is taken over a growing set, $u\mapsto d_\infty(u)$ is nonincreasing, and it is continuous since $M$ is continuous. Hence, the hypotheses are nested. $H_0^{(v)}$ implies $H_0^{(u)}$ for $u\le v$, and $\bigcap_{u}H_0^{(u)}=H_0^{(1)}$ is the retrospective null hypothesis $H_0: d_\infty\ge\Delta$. For $\delta=1$, the only window is the whole observation period, and in the level case, $H_0$ and its alternative are the hypotheses of \citet{bucher2021} with interchanged roles. We exclude this case, which leaves nothing to monitor. Let
\begin{equation*}
	u_0 = \inf\{t\in[0,1-\delta]: M(t)<\Delta\}+\delta,
\end{equation*}
where $\inf\emptyset=\infty$. If $M(0)\ge\Delta$, the null hypothesis $H_0^{(u)}$ holds for all $u\le u_0$, and the alternative $H_1^{(u)}$ holds for all $u>u_0$. Thus, $u_0$ is the last time at which the null hypothesis holds, and a detection at a time $u\le u_0$ is false. Moreover, let $\tau_\Delta=\inf\{t\in[0,1-\delta]: M(t)\le\Delta\}$ denote the onset of the first (weakly) stable interval. We say that stable intervals occur immediately after $\tau_\Delta$ if, for every $\eps>0$, there is some $t\in[\tau_\Delta,\tau_\Delta+\eps]$ with $M(t)<\Delta$. In this case, $u_0=\tau_\Delta+\delta$.

A sequential procedure is a stopping time $\hat{u}_n\in[0,1]\cup\{\infty\}$ with respect to the filtration generated by the observations, where $\{\hat{u}_n\le1\}$ signals the detection of a stable interval. We require
\begin{equation} \label{eq:seq_error}
	\limsup_{n\to\infty}\pr(\hat{u}_n\le u_0)\le\alpha.
\end{equation}
Under $H_0$, we have $u_0=\infty$, and \eqref{eq:seq_error} states that the probability of ever detecting a stable interval is asymptotically bounded by $\alpha$. If $u_0<\infty$, condition \eqref{eq:seq_error} additionally rules out detections before the first stable interval has been completed. Since the hypotheses are nested, detections after $u_0$ are correct. Hence, \eqref{eq:seq_error} corresponds to strong control of the family-wise error rate over $\{H_0^{(u)}\}_{u\in[\delta,1]}$.

\subsection{One-sided Estimation} \label{subsec:seq_estimation}

A sequential procedure requires that all quantities evaluated at time $s$ only depend on the observations up to time $s$. We therefore use one-sided estimators throughout.

\begin{assumption}[Kernel] \label{assump:seq_kernel}
	The kernel $K:\R\to[0,\infty)$ is supported on $[-1,0]$, positive on $(-1,0)$, integrates to one, and is continuously differentiable with Lipschitz continuous derivative.
\end{assumption}

An example is the quartic kernel shifted to $[-1,0]$, that is, $K(x)=\tfrac{15}{8}\{1-(2x+1)^2\}^2\id_{[-1,0]}(x)$. Write $K_h(x)=K(x/h)$. For a bandwidth $h_n\to0$ and $s\in[h_n,1]$, the one-sided local quadratic estimator is defined by
\begin{equation*}
	\big(\hat\beta_{0, n}(s),\hat\beta_{1, n}(s),\hat\beta_{2, n}(s)\big) = \argmin_{b_0,b_1,b_2\in\R}\ \sum_{i\le ns}\Big[X_{i,n}-\sum_{k=0}^{2}b_k\big(\tfrac{i}{n}-s\big)^k\Big]^2 K_{h_n}\big(\tfrac{i}{n}-s\big),
\end{equation*}
see \cite{fan1996} for local polynomial estimation. Only observations $X_{i,n}$ with $s-h_n\le i/n\le s$ enter. In the level case, we set $\hat d_n(s)=\hat\beta_{0, n}(s)-\hat g_n(s)$, where $\hat g_n(s)$ is an estimator of $g(s)$ that only depends on $X_{i,n}$, $i\le ns$. If $g$ is known, $\hat g_n=g$. In the derivative case, we set $\hat d_n(s)=\hat\beta_{1, n}(s)$.

The quadratic term plays a different role in both cases. In the level case, it removes the second-order bias. In the derivative case, it removes a first-order bias, which a one-sided local linear fit incurs because $K$ is not symmetric. Let $e_j$ denote the $j$-th unit vector in $\R^3$, let $S=\big(\int x^{j+k}K(x)\diff x\big)_{j,k=0}^{2}$, and define the equivalent kernels
\begin{equation*}
	K_j^*(x) = e_{j+1}^\top S^{-1}(1,x,x^2)^\top K(x), \qquad j=0,1.
\end{equation*}
They are supported on $[-1,0]$, inherit the smoothness of $K$ and satisfy $\int x^kK_j^*(x)\diff x=\id\{k=j\}$, for $k=0,1,2$. In the level case, let $K^*=K_0^*$, $r_n=\sqrt{nh_n}$ and $q=3$. In the derivative case, let $K^*=K_1^*$, $r_n=\sqrt{nh_n^3}$ and $q=2$. Then $r_n$ is the pointwise rate of $\hat d_n$, and, under Assumption~\ref{assump:seq_signal}, the bias of $\hat\beta_{0, n}$ and $\hat\beta_{1, n}$ is of order $h_n^q$. Define
\begin{equation*}
	\Lambda = \frac{\|(K^*)'\|_2}{\|K^*\|_2}.
\end{equation*}

For the long-run variance, we adapt the difference-based estimator of \cite{dette2019}, which compares a block of past observations with a block of future observations. Its one-sided analogue compares two past blocks. Let $\tau_n\to0$ be a bandwidth, $m_n\to\infty$ a sequence of integers with $m_n=o(n)$, and $S_{j,k}=\sum_{i=j}^kX_{i,n}$. For $i>2m_n$, let
\begin{equation*}
	Q_i = \frac{\big(S_{i-2m_n+1,\,i-m_n}-S_{i-m_n+1,\,i}\big)^2}{2m_n},
\end{equation*}
and let $\hat\sigma_n^2(s)$ be the one-sided Nadaraya-Watson estimator with kernel $K$ and bandwidth $\tau_n$, applied to the pseudo-observations $Q_i$, $2m_n<i\le ns$. Both $\hat d_n(s)$ and $\hat\sigma_n^2(s)$ are available for $s\ge\gamma_n:=\max\{h_n,\tau_n+2m_n/n\}$.

\begin{assumption}[Estimation] \label{assump:seq_estimation}
	The bandwidth $h_n\to0$ satisfies
	\begin{equation*}
		|\log h_n|^{1/2} \big\{r_nh_n^q + \xi_n(nh_n)^{-1/2}\big\} \to 0.
	\end{equation*}
	In the level case, $\sup_{s\in[\gamma_n,1]}|\hat g_n(s)-g(s)|=o_\pr\big((nh_n|\log h_n|)^{-1/2}\big)$. Moreover, $\sup_{s\in[\gamma_n,1]}|\hat\sigma_n^2(s)-\sigma^2(s)|=o_\pr(|\log h_n|^{-1})$.
\end{assumption}

The bandwidth condition is satisfied, for instance, by $h_n\asymp n^{-1/6}$ in both cases if $\chi>7/8$. For the two-sided estimator of \citet{dette2019}, Theorem~6.4 of \citet{bucher2021} yields, under their stronger assumptions, the uniform rate $\Oc_\pr(n^{-2/7})$ for $m_n\asymp n^{2/7}$ and $\tau_n\asymp n^{-1/7}$ whenever $\sigma^2$ is twice differentiable. If $\sigma^2$ is only Lipschitz continuous, $m_n\asymp n^{2/9}$ and $\tau_n\asymp n^{-2/9}$ yield the uniform rate $\Oc_\pr(n^{-2/9})$. Since $Q_i$ is a shifted version of the corresponding summands, the same arguments yield a polynomial rate for the one-sided estimator, which is considerably more than required. More specifically, the shift adds a bias of order $\Oc(m_n / n)$, which is negligible for the previous choices of $m_n$.

For $s\in[\gamma_n,1]$, define the studentized signal
\begin{equation} \label{eq:seq_T}
	\hat T_n(s) = \frac{r_n\{|\hat d_n(s)|-\Delta\}}{\|K^*\|_2\,\hat\sigma_n(s)}.
\end{equation}
By construction, $\hat T_n(s)$ is a function of $X_{i,n}$, $i\le ns$, only. Once it has been computed at time $s$, it is never revised. We refer to this property as a \emph{frozen path}. Studentizing by the local long-run variance, rather than by its maximum over a set that depends on the whole trajectory, ensures that future values of $\sigma$ never enter the calibration.

\subsection{Conservative Monitoring of Stability} \label{subsec:seq_conservative}

Observations arrive at the time points $i/n$. We therefore consider windows starting in $\Tc_n=\{i/n: i\in\N\}\cap[\gamma_n,1-\delta]$. For $c\ge0$, a window $[t,t+\delta]$, $t\in\Tc_n$, is \emph{certified} as stable at level $c$ if $\hat T_n(s)<-c$ for all $s\in[t,t+\delta]$. Equivalently,
\begin{equation*}
	|\hat d_n(s)| + c\,\frac{\|K^*\|_2\,\hat\sigma_n(s)}{r_n} < \Delta \qquad \text{for all } s\in[t,t+\delta],
\end{equation*}
that is, the upper boundary of a one-sided confidence band for $|d|$ remains within the tolerance on the whole window. The decision about the window $[t,t+\delta]$ is taken at time $t+\delta$.

Some window has been certified by time $u$ if and only if $\hat D_n(u)<-c$, where
\begin{equation*}
	\hat D_n(u)=\min_{t\in\mathcal{T}_n,\,t\le u-\delta}\ \sup_{s\in[t,t+\delta]}\hat T_n(s),\qquad u\in[\gamma_n+\delta,1].
\end{equation*}
The monitoring statistic $\hat D_n(u)$ estimates $r_n\|K^*\|_2^{-1}\inf_{t\le u-\delta}\sup_{s\in[t,t+\delta]}\{|d(s)|-\Delta\}/\sigma(s)$, which is negative if and only if $d_\infty(u)<\Delta$.

The critical value is calibrated by means of the Gaussian process
\begin{equation*}
	X(v) = \frac{1}{\|K^*\|_2}\int_\R K^*(x-v)\diff B_x, \qquad v\in\R,
\end{equation*}
where $B$ denotes a standard Brownian motion. The process $X$ is stationary with unit variance. Since $K^*$ is supported on $[-1,0]$, $X(v)$ only depends on the increments of $B$ on $[v-1,v]$. Hence, $X(v)$ and $X(u)$ are independent whenever $|v-u|>1$. The process $X$ approximates the studentized estimation error. More precisely, by (P1) and (P2) in Appendix \ref{sec:proof}, uniformly in $s\in[\gamma_n,1]$ with $|d(s)|\ge\Delta/2$,
\begin{equation}\label{eq:seq_decomposition}
	\hat T_n(s)=\frac{r_n\{|d(s)|-\Delta\}}{\|K^*\|_2\,\hat\sigma_n(s)}+\sgn\big(d(s)\big)\,X(s/h_n)+o_\pr\big(|\log h_n|^{-1/2}\big).
\end{equation}
The first term is a drift, which is nonnegative wherever $|d|\ge\Delta$. The second term is stationary noise, whose values at points more than $h_n$ apart are independent. If $M(t)\ge\Delta$, the window $[t,t+\delta]$ contains a point $s_t$ with $|d(s_t)|=M(t)\ge\Delta$. A false certification of this window therefore requires the noise to fall below $-c$ at $s_t$. Hence, the calibration reduces to bounding the probability that $\sgn(d(s))X(s/h_n)<-c$ for some $s$ with $|d(s)|\ge\Delta$. Let $\bar\Phi=1-\Phi$ denote the survival function of the standard normal distribution. In contrast to extreme value approximations of Pickands type \citep{piterbarg1996}, the following bound is nonasymptotic and holds for index sets of arbitrary length.

\begin{lemma}[Rice bound] \label{lem:seq_rice}
	Let Assumption~\ref{assump:seq_kernel} hold, $h>0$, $I=[a,b]$, and let $c:I\to[0,\infty]$ be nondecreasing. Then
	\begin{equation*}
		\pr\big(\exists s\in I: X(s/h)<-c(s)\big) \le \bar\Phi\big(c(a)\big) + \frac{\Lambda}{2\pi h}\int_a^b \exp\big(-c(s)^2/2\big)\diff s,
	\end{equation*}
	with the conventions $\bar\Phi(\infty)=\exp(-\infty)=0$. Since $X$ and $-X$ have the same distribution, the same bound holds with $X$ replaced by $-X$, that is, for the event $\{\exists s\in I: X(s/h)>c(s)\}$.
\end{lemma}

The first term accounts for the process starting below the boundary, and the second term bounds the expected number of downcrossings. For constant $c$ and long intervals, the second term dominates, and the bound reproduces the Pickands-type approximation. For short intervals, the first term dominates, and the bound yields normal quantiles.

By \eqref{eq:seq_decomposition}, the noise changes its sign with $d$. The following lemma shows that sign changes of $d$ can be ignored in the calibration.

\begin{lemma}[Sign invariance] \label{lem:seq_sign}
	Let Assumption~\ref{assump:seq_kernel} hold, $h>0$, and let $A^+,A^-\subset\R$ be Borel sets with $|s-t|>h$ for all $s\in A^+$ and $t\in A^-$. Then, for every function $c:A^+\cup A^-\to[0,\infty]$,
	\begin{align*}
		& \pr\big(\exists s\in A^+: X(s/h)<-c(s) \ \text{ or } \ \exists t\in A^-: -X(t/h)<-c(t)\big) \\
		& = \pr\big(\exists s\in A^+\cup A^-: X(s/h)<-c(s)\big).
	\end{align*}
\end{lemma}

Points at which $d$ attains the tolerance with different signs are at least $2\Delta/L_d$ apart. For large $n$, they are therefore further apart than the dependence range $h_n$ of $X(\cdot/h_n)$, such that sign changes do not affect the calibration.

For Borel sets $A\subset[0,1]$, define the \emph{exposure}
\begin{equation*}
	W_n(A)=\frac{\Lambda\,\lambda(A)}{2\pi h_n},
\end{equation*}
where $\lambda$ denotes the Lebesgue measure. The exposure measures the size of $A$ in units of the correlation length of $X(\cdot/h_n)$. The critical value is
\begin{equation} \label{eq:seq_c_bar}
	\bar c_n = \sqrt{2\log\bigg(\frac{1+W_n([\gamma_n,1])}{\alpha}\bigg)}.
\end{equation}

The critical value $\bar c_n$ controls the noise on the whole observation period. A false certification of a window with $M(t)\ge\Delta$, however, requires the noise to fall below $-c$ at every point of the window at which $|d|\ge\Delta$, and a bounded number of such points suffices to catch all these windows.

\begin{lemma}[Covering]\label{lem:seq_covering}
	Let $\delta > 0$, $C \subset [\gamma_n,1]$ be closed, and let $\Tc \subset [\gamma_n,1-\delta]$ be finite with $C \cap [t,t+\delta] \neq \emptyset$ for all $t\in\Tc$. Then there are $J\le J_\delta = 2\lceil(1-\gamma_n)/\delta\rceil$ points $p_1<\dots<p_J$ in $C$ such that every window $[t, t + \delta]$, $t\in\Tc$, contains one of them.
\end{lemma}

Applied to $C=\{s\in[\gamma_n,1]:|d(s)|\ge\Delta\}$ and $\Tc = \{t\in\Tc_n: M(t)\ge\Delta\}$, Lemma~\ref{lem:seq_covering} shows that a false certification requires the noise to fall below $-c$ at one of at most $J_\delta$ points, which only depend on $d$. By \eqref{eq:seq_decomposition} and the union bound, false certifications are therefore also controlled by the critical value $c_\delta = \bar\Phi^{-1}(\alpha/J_\delta)$, which does not grow with $n$. We use
\begin{equation}\label{eq:seq_c_n}
	\tilde c_n = \min\{\bar c_n, c_\delta\}.
\end{equation}
For $\delta=0$, a stable interval reduces to a point with $|d|<\Delta$, Lemma~\ref{lem:seq_covering} does not apply, and we set $c_\delta=\infty$, that is, $\tilde c_n=\bar c_n$.

\paragraph{Procedure 1 (conservative monitoring of stability).} Let
\begin{equation*}
	\hat{\Cc}_n=\Big\{t\in\Tc_n: \sup_{s\in[t,t+\delta]}\hat T_n(s)<-\tilde c_n\Big\}
\end{equation*}
denote the set of windows that are certified if monitoring is continued until the end of the observation period. Stop at $\hat{u}_n=\min\hat{\Cc}_n+\delta$, with $\min\emptyset=\infty$, and report the stable window $[\hat{t}_n,\hat{t}_n+\delta]$, where $\hat{t}_n=\hat{u}_n-\delta$.

\medskip

The procedure only reports the first certified window, whereas the set $\hat\Cc_n$ is used to formulate simultaneous guarantees, which become relevant if monitoring is continued, see Section~\ref{subsec:seq_change}. Since $\tilde c_n$ is deterministic and the path is frozen, $u\mapsto\hat D_n(u)$ is nonincreasing and $\{\hat u_n\le1\} = \{\hat D_n(1)<-\tilde c_n\}$. Monitoring is therefore equivalent to a single test at the end of the observation period, which may be stopped early, and the repeated looks at the data do not affect the level. The price for this simplicity is that $\tilde c_n$ allows for $J_\delta$ well-separated contacts, although $|d|$ typically attains the tolerance at one or two points, and that $|\hat d_n|$ has to stay below $\Delta$ by the margin $\tilde c_n\|K^*\|_2\hat\sigma_n(s)/r_n$ at every point of the window, although false certifications only arise near the tolerance. For narrow tolerance bands, where the margin is large compared with $\Delta$, the latter can prevent certification even if $|d|$ stays well below the tolerance.

\begin{theorem}[Conservative monitoring of stability] \label{thm:seq_conservative}
	Let Assumptions \ref{assump:seq_errors}, \ref{assump:seq_signal}, \ref{assump:seq_kernel} and \ref{assump:seq_estimation} hold. Then the following assertions hold.
	\begin{enumerate}
		\item[(i)] $\liminf_{n\to\infty}\pr\big(M(t)<\Delta \text{ for all } t\in\hat{\Cc}_n\big)\ge 1-\alpha$. In particular, $\limsup_{n\to\infty}\pr\big(\hat{u}_n\le1,\, M(\hat{t}_n)\ge\Delta\big)\le\alpha$.
		\item[(ii)] $\limsup_{n\to\infty}\pr(\hat{u}_n\le u_0)\le\alpha$. In particular, $\limsup_{n\to\infty}\pr(\hat{u}_n\le1)\le\alpha$ under $H_0$.
		\item[(iii)] If $d_\infty<\Delta$, then $\pr(\hat{u}_n\le1)\to1$. If, in addition, stable intervals occur immediately after $\tau_\Delta$, then $\hat{u}_n\convp u_0$.
	\end{enumerate}
\end{theorem}

Assertion (i) is considerably stronger than control of the level. With asymptotic probability at least $1-\alpha$, the reported window is a genuine stable interval, and so is every window that is certified if monitoring is continued, for every signal and irrespective of whether $H_0$ holds. By (iii), the detection delay $\hat u_n-u_0$ vanishes asymptotically, and $\hat t_n$ is a sequential estimator of the onset $\tau_\Delta$ with the guarantee in (i).

Theorem~\ref{thm:seq_conservative} also holds with $\bar c_n$ in place of $\tilde c_n$. For $\delta > 0$, we have $\tilde c_n=c_\delta$ for all large $n$, and the proof bounds the probability of a false certification by $J_\delta \bar\Phi(c_\delta) + o(1)$, ignoring the drift in \eqref{eq:seq_decomposition}. Since the drift is large where $|d|$ is well above $\Delta$, the level is only exhausted if $|d|$ attains the tolerance at about $J_\delta$ well-separated points, for instance at isolated points slightly more than $\delta/2$ apart.

\begin{remark}[Simulated critical values]\label{rem:seq_simulation}
	The process $X$ does not depend on $\sigma$. Hence, $\bar c_n$ in \eqref{eq:seq_c_bar} and \eqref{eq:seq_c_n} can be replaced by the simulated $(1-\alpha)$-quantile of $\sup_{s\in[\gamma_n,1]}X(s/h_n)$, computed before monitoring starts. By Lemma~\ref{lem:seq_sign}, no adjustment for sign changes of $d$ is required. This removes the slack of Lemma~\ref{lem:seq_rice}, but not the conservativeness due to the calibration over the full observation period.
\end{remark}

\subsection{Localized Monitoring} \label{subsec:seq_spending}

False certifications can only occur in windows where $|d|$ is close to the tolerance. In the sequential setting, this region is not known in advance and is only revealed gradually. We therefore only check this region, either with the critical value of Procedure~1 or with thresholds that distribute the level along the region as it is revealed.

\begin{figure}[t]
	\centering
	\includegraphics[width=\textwidth]{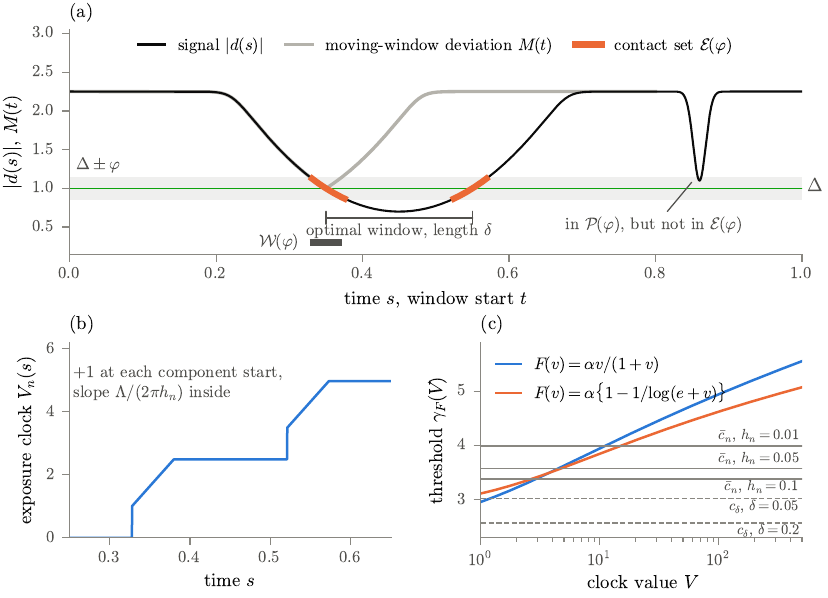}
	\caption{Localized calibration. (a) Signal $|d|$ at the boundary of the null hypothesis, moving-window deviation $M$ (gray, plotted at the window start) and contact set $\Ec(\phi)$ (orange). The dip lies in the band $\Delta\pm\phi$, but all windows containing it exceed $\Delta+\phi$. (b) Exposure clock on $\Ec(\phi)$ for $h_n=0.05$. (c) Thresholds $\gamma_F(V)$ of two spending functions, critical values $\bar c_n$ for three bandwidths and $c_\delta$ for two minimal durations (dashed, $\gamma_n=0$), $\alpha=0.05$.}
	\label{fig:spending}
\end{figure}

\paragraph{Contact sets.} For $\phi\ge0$, let
\begin{equation*}
	\Pc(\phi) = \big\{s\in[0,1]: \big||d(s)|-\Delta\big|\le\phi\big\}, \qquad \Wc(\phi) = \{t\in[0,1-\delta]: M(t)\le\Delta+\phi\},
\end{equation*}
and define the \emph{contact sets} $\Ec(\phi)=\Pc(\phi)\cap\big(\Wc(\phi)+[0,\delta]\big)$ and $\Ec=\Ec(0)$. 
Thus, $\Ec$ contains the points at which $|d|$ attains the tolerance within a window that does not exceed it. Figure~\ref{fig:spending}(a) illustrates the contact sets. At the boundary of the null hypothesis, $d_\infty=\Delta$, the set $\Ec$ is the extremal set of \cite{stableinterval_main} and consists of the points at which $|d|$ attains its maximum over an optimal window, whereas $\Ec(\phi)=\emptyset$ for small $\phi$ in the interior of the null hypothesis. Unlike the estimated extremal sets, which are defined relative to the estimated minimax deviation, the contact sets are centered at the tolerance. This is essential in the sequential setting, since the running minimum $d_\infty(u)$ decreases over time, and sets centered at its estimate would change retrospectively.

Let $\phi_n\to0$. The plug-in versions $\hat\Pc(\phi_n)$, $\hat\Wc(\phi_n)$ and $\hat\Ec(\phi_n)$ are obtained by replacing $d$ and $M$ by $\hat d_n$ and $\hat M_n(t)=\sup_{s\in[t,t+\delta]}|\hat d_n(s)|$, restricted to $[\gamma_n,1]$ and $[\gamma_n,1-\delta]$, respectively. Whether a point $s$ belongs to $\hat\Pc(\phi_n)$ is determined at time $s$, and whether a window start $t$ belongs to $\hat\Wc(\phi_n)$ is determined at time $t+\delta$. Neither decision is revised later. At time $u$, the revealed part of the estimated contact set is
\begin{equation*}
	\hat\Ec_u(\phi_n)=\hat\Pc(\phi_n)\cap\Big(\big(\hat\Wc(\phi_n)\cap[\gamma_n,u-\delta]\big)+[0,\delta]\Big).
\end{equation*}

\begin{lemma}[Left-to-right revelation] \label{lem:seq_revelation}
	Let $x<s$ be elements of $\hat\Ec(\phi_n)$ and $u\in[0,1]$. If $s\in\hat\Ec_u(\phi_n)$, then $x\in\hat\Ec_u(\phi_n)$.
\end{lemma}

Hence, the revealed set $\hat\Ec_u(\phi_n)$ is always an initial segment of $\hat\Ec(\phi_n)$. In particular, the components of $\hat\Ec(\phi_n)$ appear in chronological order, and the starting point of each component is known as soon as the component appears.

\paragraph{Thresholds.} Procedure~2 below checks the points of $\hat{\Ec}(\phi_n)$ with thresholds $c_n(s)$. For a fixed reference and $t\in\hat{\Wc}(\phi_n)$, all points of $[t,t+\delta]$ at which $|d|\ge\Delta$ are checked, with probability converging to one, see the proof of Theorem~\ref{thm:seq_spending}. A false certification therefore again requires the noise to fall below the thresholds at all these points, and Lemma~\ref{lem:seq_covering} applies. Hence, the constant \emph{covering thresholds} $c_n(s)=\tilde c_n$ can be used. If the reference $g$ depends on the window, Lemma~\ref{lem:seq_covering} does not apply (Remark~\ref{rem:window_reference}), and the level is distributed along the contact set as it is revealed, by the \emph{spending thresholds} defined next.

\paragraph{Exposure clock and spending function.} Denote the components of $\hat\Ec(\phi_n)$ in chronological order by $[\hat a_k,\hat b_k]$, $k=1,\dots,\hat L_n$, where $\hat a_k=\hat b_k$ for isolated points. On each component, $|\hat d_n|\ge\Delta-\phi_n>0$, such that the sign of $\hat d_n$ is constant. For $s\in\hat\Ec(\phi_n)$, define the \emph{exposure clock}
\begin{equation*}
	V_n(s) = W_n\big(\hat\Ec(\phi_n)\cap[\gamma_n,s)\big) + \sum_{k:\,\hat a_k\le s}\hat\iota_k,
\end{equation*}
where $\hat\iota_1=1$ and, for $k\ge2$, $\hat\iota_k=\min\{1,W_n((\hat b_{k-1},\hat a_k))\}$ if $\hat d_n$ has the same sign on the $(k-1)$-th and the $k$-th component, and $\hat\iota_k=1$ otherwise. By Lemma~\ref{lem:seq_revelation}, $V_n(s)$ is known as soon as $s$ is revealed.
	
The exposure clock counts the effectively independent chances for a false certification that have been revealed so far. By Lemma~\ref{lem:seq_rice}, a false certification within a component $[a,b]$ requires the studentized error either to lie below the threshold at $a$, which has probability at most $\bar\Phi(c(a))$, or to cross it downwards in $(a,b]$, where the expected number of crossings is at most $\{\Lambda/(2\pi h_n)\}\int_a^b e^{-c(s)^2/2}\diff s$. Hence, each component start counts as one chance, and each unit of exposure as one further chance. If a component starts shortly after the previous one, with the same sign, Lemma~\ref{lem:seq_rice} can also be applied to both components and the gap at once, and the clock uses the smaller of both counts $\hat\iota_k$. Asymptotically, sign changes across such short gaps do not occur, see Step~4 in the proof of Theorem~\ref{thm:seq_spending}, such that the distinction of signs only matters in finite samples. In particular, $V_n(s) \le 1 + W_n([\gamma_n,s))$ as long as $\hat d_n$ does not change its sign, so that the localized clock never runs ahead of the clock of the full observation period. The spending function distributes the level over these chances, as $\alpha$-spending functions distribute it over the information time of a group sequential design \citep{lan1983}. Here, however, the clock measures accumulated multiplicity rather than accumulated information.

A \emph{spending function} is a concave, nondecreasing function $F:[0,\infty)\to[0,\alpha]$ with $F(0)=0$. Let $F'$ denote its right derivative and $\gamma_F(v)=\sqrt{2\log^+\{1/F'(v)\}}$, where $\log^+x=\max\{\log x,0\}$ and $\gamma_F(v)=\infty$ if $F'(v)=0$. For $s\in\hat{\Ec}(\phi_n)$, the spending threshold is
\begin{equation}\label{eq:seq_thresholds}
	c_n(s)=\gamma_F\big(V_n(s)\big).
\end{equation}
By the choice of $\gamma_F$, the level spent while the clock advances from $v$ to $v'$ is at most $F(v')-F(v)$, such that the total level never exceeds $\alpha$, see the proof of Theorem~\ref{thm:seq_spending}. Since $F'$ is nonincreasing, the thresholds increase with the clock. Figure~\ref{fig:spending}(b) and (c) show the exposure clock and the resulting thresholds.

\paragraph{Procedure 2 (localized monitoring of stability).} A window with start $t\in\Tc_n$ is certified if
\begin{equation*}
	t\in\hat\Wc(\phi_n) \qquad\text{and}\qquad \hat T_n(s)<-c_n(s) \ \text{ for all } s\in[t,t+\delta]\cap\hat\Pc(\phi_n),
\end{equation*}
where $c_n(s)$ denotes the covering thresholds $\tilde c_n$ or the spending thresholds \eqref{eq:seq_thresholds}.
Let $\hat\Cc_{n, F}$ denote the set of windows that are certified if monitoring is continued until the end of the observation period. Stop at $\hat{u}_{n, F}=\min\hat\Cc_{n, F}+\delta$, and report the stable window $[\hat t_{n, F},\hat t_{n, F}+\delta]$, where $\hat t_{n, F}=\hat{u}_{n, F}-\delta$.

\medskip

The decision about the window $[t,t+\delta]$ is taken at time $t+\delta$. Since $t\in\hat\Wc(\phi_n)$, all points of $[t,t+\delta]\cap\hat\Pc(\phi_n)$ belong to $\hat\Ec_{t+\delta}(\phi_n)$ at this time. By Lemma~\ref{lem:seq_revelation}, their thresholds only depend on revealed data. Every threshold is fixed when its point is revealed and is never revised. Hence, $\hat{u}_{n, F}$ is a stopping time and certifications are irreversible. Points of $[t,t+\delta]$ outside $\hat\Pc(\phi_n)$ need not be checked, since $t\in\hat\Wc(\phi_n)$ implies $|\hat d_n(s)|<\Delta-\phi_n$ for these points.

With the covering thresholds, Procedure~2 certifies every window that Procedure~1 certifies, since $\hat T_n(s)<-\tilde c_n$ for all $s\in[t,t+\delta]$ implies $|\hat d_n|<\Delta$ on $[t,t+\delta]$ and hence $t\in\hat{\Wc}(\phi_n)$. It only differs from Procedure~1 in that points with $|\hat d_n(s)|<\Delta-\phi_n$ are not checked. Hence, it certifies a window $[t,t+\delta]$ if and only if $|\hat d_n(s)|<\Delta-\min\{\phi_n,\tilde c_n\|K^*\|_2\hat\sigma_n(s)/r_n\}$ for all $s\in[t,t+\delta]$, that is, the margin of Procedure~1 is capped at $\phi_n$. With the spending thresholds and $\bar c_n$ in place of $\tilde c_n$, Procedure~1 is the special case of Procedure~2 without localization and with linear spending. Indeed, for $\phi_n=\infty$, all points of a window are checked, and the clock runs on $\hat\Ec(\phi_n)=[\gamma_n,1]$, a single component. For $F_{\mathrm{lin}}(v)=\alpha\min\{v/\bar V_n,1\}$ with $\bar V_n=1+W_n([\gamma_n,1])$, we obtain $V_n(s)=1+W_n([\gamma_n,s))<\bar V_n$, and hence $c_n(s)=\sqrt{2\log(\bar V_n/\alpha)}=\bar c_n$ for all $s\in[\gamma_n,1)$.

\begin{assumption}[No early contacts] \label{assump:seq_contact}
	There are $\eta,\phi_0>0$ such that $\Ec(\phi_0)\cap[0,\eta+\delta)=\emptyset$.
\end{assumption}

The assumption excludes contacts at the very beginning of the observation period, where the estimators are not yet available. Under $H_0$ with $d_\infty>\Delta$, it holds trivially, since $\Ec(\phi)=\emptyset$ for small $\phi$. Theorem~\ref{thm:seq_spending} requires the assumption only for the spending thresholds, and no further condition on the contact set, whose geometry only determines the power, see Proposition~\ref{prop:seq_local}.

\begin{theorem}[Localized monitoring of stability] \label{thm:seq_spending}
	Let Assumptions~\ref{assump:seq_errors}, \ref{assump:seq_signal}, \ref{assump:seq_kernel} and~\ref{assump:seq_estimation} hold, and let $\phi_n\to0$ with $\sqrt{|\log h_n|}=o(r_n\phi_n)$. Then assertions (i)-(iii) of Theorem~\ref{thm:seq_conservative} hold for $\hat{\Cc}_{n,F}$, $\hat u_{n,F}$ and $\hat t_{n,F}$ with the covering thresholds. If, in addition, Assumption~\ref{assump:seq_contact} holds and $F$ is a spending function, they also hold with the spending thresholds.
\end{theorem}

With the spending thresholds, the exposure clock only accumulates over the contact set at the boundary of the null hypothesis, and the contact geometry enters only through the clock. If $\Ec$ consists of finitely many points at which $|d|$ attains the tolerance with nonvanishing derivative, $\Ec(\phi_n)$ lies in finitely many intervals of length $\Oc(\phi_n)$, see the proof of Proposition~\ref{prop:seq_local}. For $\phi_n=\Oc(h_n)$, the exposure of the contact set then remains bounded, whereas the exposure $W_n([\gamma_n,1])$ of the full observation period grows as $h_n^{-1}$. This translates into bounded thresholds, without the covering argument of Lemma~\ref{lem:seq_covering}. To formalize the resulting gain over $\bar c_n$, let $\mu$ be a mean function at the boundary of the null hypothesis, that is, $d_\infty=\Delta$, and shrink its signal towards zero. More precisely, let $\kappa_n\to\infty$ with $\kappa_n=o(r_n)$, let $\lambda_n=1-\kappa_n/(r_n\Delta)$, and consider the mean functions
\begin{equation} \label{eq:seq_local_alt}
	\mu_n=g+\lambda_n(\mu-g) \quad\text{in the level case}, \qquad \mu_n=\lambda_n\mu \quad\text{in the derivative case}.
\end{equation}
The signal of $\mu_n$ is $\lambda_nd$, whose minimax deviation $\Delta-\kappa_n/r_n$ lies below the tolerance. Hence, $\mu_n$ belongs to the alternative, but the margin $\kappa_n/r_n$ by which its stable intervals undercut the tolerance vanishes as $n\to\infty$.

\begin{proposition}[Local alternatives] \label{prop:seq_local}
	Let the assumptions of Theorem~\ref{thm:seq_spending} and Assumption~\ref{assump:seq_contact} hold with $\delta > 0$, $d_\infty=\Delta$, $\phi_n=\Oc(h_n)$ and $F'>0$, where, in the level case, $\hat g_n=g$ for a known reference $g$ that is twice differentiable with Lipschitz continuous second derivative. Suppose that the contact set $\Ec$ is finite and that $d'(x)\neq0$ for all $x\in\Ec$. If the observations follow \eqref{eq:seq_model} with $\mu_n$ from \eqref{eq:seq_local_alt} in place of $\mu$, the following assertions hold.
	\begin{enumerate}
		\item[(i)] Procedure~2 certifies a window as stable, and thus rejects $H_0$, with probability converging to one, with the covering as well as with the spending thresholds, that is, $\pr(\hat u_{n,F}\le1)\to1$.
		\item[(ii)] If $\kappa_n\le(1-\eps)\|K^*\|_2\min_{x\in\Ec}\sigma(x)\,\bar c_n$ for some $\eps>0$, Procedure~1 with $\bar c_n$ in place of $\tilde c_n$ certifies a window as stable with asymptotic probability at most $\alpha$, that is, $\limsup_{n\to\infty}\pr(\hat u_n\le1)\le\alpha$.
		\item[(iii)] Procedure~1 certifies a window as stable with probability converging to one, that is, $\pr(\hat u_n\le1)\to1$.
	\end{enumerate}
\end{proposition}

Thus, both procedures certify stable intervals as soon as their margin $\kappa_n/r_n$ below the tolerance exceeds the pointwise precision $r_n^{-1}$ of $\hat d_n$ by an arbitrarily slowly growing factor. With $\bar c_n$, Procedure~1 requires $\kappa_n$ to be of the order $\bar c_n\asymp\sqrt{2\log(1/h_n)}$, and the covering argument of Lemma~\ref{lem:seq_covering} removes this logarithmic factor. The spending thresholds remove it without Lemma~\ref{lem:seq_covering}, since they remain bounded on the estimated contact set, see Step~2 in the proof of Proposition~\ref{prop:seq_local}. They depend on the number of contacts rather than on $J_\delta$ and also apply to window-dependent references (Remark~\ref{rem:window_reference}). These gains are specific to local alternatives. Under a fixed alternative, windows with $M(t)<\Delta-\kappa$, for some $\kappa>0$, satisfy $t\in\hat{\Wc}(\phi_n)$ and $[t,t+\delta] \cap \hat{\Pc}(\phi_n) = \emptyset$ with probability converging to one, and are therefore certified by Procedure~2 irrespective of the thresholds. If $|d|$ approaches the tolerance more slowly, the exposure of $\Ec(\phi_n)$ is larger, and bounded spending thresholds require a smaller $\phi_n$. If $\lambda(\Ec)>0$, the exposure of the contact set is of the same order as $W_n([\gamma_n,1])$, such that the spending thresholds yield no gain in the rate over $\bar c_n$.

\begin{remark}[Choice of the thresholds]\label{rem:seq_spending}
	Since the exposure clock is at least one on $\hat{\Ec}(\phi_n)$ and $\gamma_F$ is nondecreasing, the covering thresholds are smaller than the spending thresholds whenever $\tilde c_n < \gamma_F(1)$. For $\alpha=0.05$ and $F(v)=\alpha v/(1+v)$, we have $\gamma_F(1) = \sqrt{2\log(4/\alpha)} \approx 2.96 \approx \bar\Phi^{-1}(\alpha/32.6)$. Hence, $\tilde c_n \le c_\delta < \gamma_F(1)$ whenever $J_\delta \le 32$, for instance if $\delta \ge 1/16$, and Procedure~2 then certifies with the covering thresholds every window that it certifies with the spending thresholds. Among spending functions, a concave $F$ lowers the thresholds at small clock values at the price of larger thresholds at large clock values. It is therefore most useful if the contact region is short and reached early. For $F(v) = \alpha v/(\omega+v)$, $\omega>0$, the thresholds are $\gamma_F(V) = \sqrt{2\log\{(\omega+V)^2/(\alpha\omega)\}}$. The function $F(v) = \alpha\{1-1/\log(e+v)\}$ spends the level more slowly, with $\gamma_F(V)^2 = 2\log(V/\alpha) + 4\log\log V + o(1)$ as $V\to\infty$. The mixture $\tfrac{1}{2}F + \tfrac{1}{2}F_{\mathrm{lin}}$, with $F_{\mathrm{lin}}$ as above, guarantees that the spending thresholds never exceed the critical value \eqref{eq:seq_c_bar} at level $\alpha/2$, as long as $V_n(s)<\bar V_n$. Figure~2(c) compares these thresholds with $\bar c_n$ and $c_\delta$. For $F(v)=\alpha v/(1+v)$, we have $\gamma_F(V)^2-\bar c_n^2=2\log\{(1+V)^2/(1+W_n([\gamma_n,1]))\}$, such that the thresholds exceed $\bar c_n$ once the clock exceeds $\{1+W_n([\gamma_n,1])\}^{1/2}-1$. For the shifted quartic kernel in the level case, $h_n=0.05$, $\gamma_n=0$ and $\alpha=0.05$, we have $\bar c_n \approx 3.57$, and this happens for clock values above $4.5$.
\end{remark}

\subsection{Monitoring for Relevant Changes} \label{subsec:seq_change}

After a stable window $[\hat{t}_n,\hat{t}_n+\delta]$ has been certified at time $\hat{u}_n$, we continue monitoring and aim at detecting relevant changes. A change is described by a change signal $e$ and a change tolerance $\Delta_c>0$. We consider two cases.
\begin{enumerate}
	\item[(C1)] $e=d$ and $\Delta_c\ge\Delta$. A relevant change means that the signal leaves the enlarged tolerance band $[-\Delta_c,\Delta_c]$. The difference $\Delta_c-\Delta$ acts as a buffer, which prevents alarms due to fluctuations within the tolerance band. 
	\item[(C2)] $e=\mu-b(\hat{t}_n)$, where $b(t)=\delta^{-1}\int_t^{t+\delta}\mu(x)\diff x$ denotes the mean level on the window $[t,t+\delta]$. A relevant change means that the mean function deviates from its level on the certified stable window by more than $\Delta_c$. This case requires $\delta > 0$ and is natural if stability is described by the derivative, $d=\mu'$, such that the stable level is not known in advance.
\end{enumerate}
To exclude alarms due to short excursions, we require relevant changes to persist for a minimal duration $\delta_c\in[0,1)$. Let
\begin{equation*}
	N(t)=\inf_{s\in[t,t+\delta_c]}|e(s)|.
\end{equation*}
A relevant change occurs in the window $[t,t+\delta_c]$ if $N(t)>\Delta_c$, that is, if $|e|$ exceeds the change tolerance on the whole window. For $\delta_c=0$, this reduces to a pointwise exceedance, as in the sup-norm formulation of relevant changes in \cite{bucher2021}.

In case (C1), we estimate $e$ by $\hat e_n=\hat d_n$, with rate $r_n^c=r_n$ and equivalent kernel $K^{*c}=K^*$. In case (C2), we set $\hat e_n(s)=\hat\beta_{0, n}(s)-\hat b_n$, where
\begin{equation*}
	\hat b_n = \frac{1}{\lfloor n\delta\rfloor}\sum_{i=n\hat{t}_n+1}^{n\hat{t}_n+\lfloor n\delta\rfloor}X_{i,n}
\end{equation*}
is the average over the certified window, with rate $r_n^c=\sqrt{nh_n}$ and equivalent kernel $K^{*c}=K_0^*$. Let $\Lambda^c$ and $W_n^c$ be defined as $\Lambda$ and $W_n$, with $K^*$ replaced by $K^{*c}$, and define
\begin{equation*}
	\hat T_n^c(s) = \frac{r_n^c\{|\hat e_n(s)|-\Delta_c\}}{\|K^{*c}\|_2\,\hat\sigma_n(s)}.
\end{equation*}

\paragraph{Procedure 3 (monitoring for relevant changes).} Run Procedure 1 at level $\alpha_s\in(0,1)$. After $\hat{u}_n$, a change window $[t,t+\delta_c]$, $t\in\Tc_n^c=\{i/n:i\in\N\}\cap[\hat{u}_n,1-\delta_c]$, is certified at time $t+\delta_c$ if $\hat T_n^c(s)>c_n^c$ for all $s\in[t,t+\delta_c]$, where
\begin{equation} \label{eq:seq_c_change}
	c_n^c = \sqrt{2\log\bigg(\frac{\varrho\,\{1+W_n^c([\gamma_n,1])\}}{\alpha_c}\bigg)},
\end{equation}
with $\varrho=1$ in case (C1) and $\varrho=2$ in case (C2). Raise an alarm at $\hat{v}_n=\min\{t+\delta_c: t\in\Tc_n^c \text{ certified}\}$, with $\min\emptyset=\infty$, and report the change window $[\hat{v}_n-\delta_c,\hat{v}_n]$.

\medskip

The certification of a change is the mirror image of the certification of stability. A change window is certified if the lower boundary of a one-sided confidence band for $|e|$ exceeds the change tolerance on the whole window, that is, $|\hat e_n(s)|-c_n^c\|K^{*c}\|_2\hat\sigma_n(s)/r_n^c>\Delta_c$ for all $s\in[t,t+\delta_c]$. In case (C2), the baseline depends on the data through $\hat{t}_n$, such that the band has to hold uniformly over all baselines. Since $\mu(s)$ may lie above one possible baseline and below another, both tails have to be controlled, which explains the factor $\varrho=2$. If only increases (decreases) are relevant, $|\hat e_n|$ can be replaced by $\hat e_n$ ($-\hat e_n$) in case (C2), and $\varrho=1$ suffices. In case (C1), a false alarm requires $\hat T_n^c > c_n^c$ at every point of a change window with $N(t)\le\Delta_c$, in particular at the points where $|d|\le\Delta_c$. By Lemma~\ref{lem:seq_covering} with $\delta_c>0$ in place of $\delta$, all such change windows contain one of at most $J_{\delta_c} = 2\lceil(1-\gamma_n) / \delta_c\rceil$ fixed points of this kind, such that $c_n^c$ can be replaced by $\min\{c_n^c, \bar\Phi^{-1}(\alpha_c/J_{\delta_c})\}$. We use this critical value in Section~\ref{subsec:simulation}. In case (C2), the points where $|\mu-b(\hat t_n)|\le\Delta_c$ depend on the random baseline, and Lemma~\ref{lem:seq_covering} does not apply.

\begin{theorem}[Monitoring for relevant changes] \label{thm:seq_change}
	Let the assumptions of Theorem~\ref{thm:seq_conservative} hold, with $\alpha$ replaced by $\alpha_s$. In case (C2), let Assumption~\ref{assump:seq_estimation} additionally hold for the level estimator $\hat\beta_{0,n}$, that is, with $r_n=\sqrt{nh_n}$ and $q=3$. Then the following assertions hold.
	\begin{enumerate}
		\item[(i)] With asymptotic probability at least $1-\alpha_s-\alpha_c$, every window in $\hat{\Cc}_n$ is stable, and every certified change window $[t,t+\delta_c]$ satisfies $N(t)>\Delta_c$. That is,
		\begin{equation*}
			\liminf_{n\to\infty}\pr\big(M(t)<\Delta \text{ for all } t\in\hat{\Cc}_n, \text{and } N(t)>\Delta_c \text{ for all certified } t\in\Tc_n^c\big)\ge1-\alpha_s-\alpha_c.
		\end{equation*}
		\item[(ii)] Suppose that $\hat{u}_n\convp u_0<1$, and, in case (C2), let $N$ be defined with the baseline $b(u_0-\delta)$. If $N(t)>\Delta_c$ for some $t\in[u_0,1-\delta_c]$, then $\pr(\hat{v}_n\le1)\to1$.
		\item[(iii)] Under the assumptions of (ii), let $v_0=\inf\{t\in[u_0,1-\delta_c]: N(t)\ge\Delta_c\}$, and suppose that $v_0>u_0$ and that relevant changes occur immediately after $v_0$, that is, for every $\eps>0$, there is some $t\in[v_0,v_0+\eps]$ with $N(t)>\Delta_c$. Then $\hat{v}_n\convp v_0+\delta_c$.
		
	\end{enumerate}
\end{theorem}
The theorem also holds if Procedure~1 is replaced by Procedure~2 under the assumptions of Theorem~\ref{thm:seq_spending} and, in case (C1), if $c_n^c$ is replaced by $\min\{c_n^c,\bar\Phi^{-1}(\alpha_c/J_{\delta_c})\}$. In case (C1), Procedure~3 can be localized as in Section~\ref{subsec:seq_spending}, with contact sets centered at $\Delta_c$ and this critical value or the exposure clock started at $\gamma_n$, since the start $\hat{u}_n$ of the monitoring is random. In case (C2), the contact set would depend on the random baseline $b(\hat t_n)$, and we use the conservative critical value \eqref{eq:seq_c_change}. Assertion (i) refers to this random baseline, but since the bound holds uniformly over all baselines, no conditioning on the stability phase is required.

\begin{remark}[Alternating monitoring] \label{rem:seq_alternating}
	After a change alarm, monitoring for a new stable state can be restarted, for instance to wait for a new steady state after an intervention, followed by monitoring for relevant changes, and so on. The guarantee in assertion (i) is simultaneous over all windows of the observation period and, in case (C2), uniform over all baselines. Hence, with asymptotic probability at least $1-\alpha_s-\alpha_c$, all certified stable windows and all change alarms are correct simultaneously, irrespective of the number of restarts.
\end{remark}

\subsection{Practical Aspects} \label{subsec:seq_practical}

\begin{remark}[Two-sided estimation] \label{rem:seq_two_sided}
	If a decision lag is acceptable, the one-sided estimators may be replaced by two-sided estimators based on a symmetric kernel, such as the jackknife local linear estimator in the level case \citep{schucany1977}, the local linear derivative estimator and the long-run variance estimator of \cite{dette2019}. Then $\hat d_n(s)$ and $\hat\sigma_n(s)$ depend on the observations up to time $s+\ell_n$, with $\ell_n=\max\{h_n,\tau_n+m_n/n\}$. All procedures and results carry over, with the symmetric equivalent kernel, the dependence range $2h_n$ in Lemma~\ref{lem:seq_sign}, and all decision times shifted by $\ell_n$. In return, the variance is considerably smaller. 
	Kernels supported on $[-1,\vartheta]$, with $0<\vartheta<1$, interpolate between both options.
\end{remark}

\begin{remark}[Window-dependent references]\label{rem:window_reference}
	If the stable level is unknown and $\delta > 0$, the reference in the level case may depend on the window, such as the mean $g_I=\delta^{-1}\int_I\mu(x)\diff x$ of $\mu$ over a window $I$ of length $\delta$, estimated by the mean of the observations in $I$. Its estimation error is $\Oc_\pr(n^{-1/2})$, uniformly over all windows (see $B_n$ in the proof of Theorem~\ref{thm:seq_change}), and thus negligible in the sense of Assumption~\ref{assump:seq_estimation}. A point may, however, lie above the reference of one window and below that of another, such that Lemma~\ref{lem:seq_sign} does not apply, and different windows may require exceedances at different points, such that Lemma~\ref{lem:seq_covering} does not apply either. As in case (C2), both tails are therefore calibrated, that is, $\alpha$ is replaced by $\alpha/2$ in \eqref{eq:seq_c_bar} and in the spending function, and Procedures~1 and~2 use $\bar c_n$ and the spending thresholds, respectively. With this calibration, the proof of Theorem~\ref{thm:seq_conservative} carries over. For Procedure~2, the contact set is the union of the contact sets of all windows, and gaps are merged irrespective of the sign, that is, $\hat\iota_k=\min\{1,W_n((\hat b_{k-1},\hat a_k))\}$ for all $k\ge2$. Since a point can join this set only when a later window is completed, Lemma~\ref{lem:seq_revelation} does not apply. The window $[t,t+\delta]$ is therefore checked with the thresholds $\gamma_F\{V_n(t)+1+W_n((t,s])\}$, $s\in[t,t+\delta]$, where $V_n(t)$ is defined as in Section~\ref{subsec:seq_spending} also for $t\notin\hat{\Ec}(\phi_n)$. These thresholds only depend on observations up to time $t+\delta$ and are at least as large as the spending thresholds \eqref{eq:seq_thresholds} of the complete contact set, such that the proof of Theorem~\ref{thm:seq_spending} for the spending thresholds carries over.
\end{remark}

\begin{remark}[Trend-robust variance estimation]\label{rem:seq_variance}
	In finite samples, the pseudo-observations $Q_i$ are inflated by trends of $\mu$, since the two blocks have different means. For a linear trend with slope $\mu'$, the bias of $Q_i$ equals $m_n^3\mu'^2/(2n^2)$. This is asymptotically negligible, but can be considerable for steep transitions, such as the settling phase before a stable interval. Comparing three blocks,
	\begin{equation*}
		Q_i=\frac{\big(S_{i-3m_n+1,\,i-2m_n}-2S_{i-2m_n+1,\,i-m_n}+S_{i-m_n+1,\,i}\big)^2}{6m_n},\qquad i>3m_n,
	\end{equation*}
	removes linear trends. The same arguments yield a polynomial rate for the resulting estimator, and $\gamma_n$ is replaced by $\max\{h_n,\tau_n+3m_n/n\}$. We use this version in Section \ref{sec:empirical}.
\end{remark}

\begin{remark}[Tuning parameters]\label{rem:seq_tuning}
	All tuning parameters, that is, $h_n$, $\tau_n$, $m_n$, $\phi_n$ and $F$, as well as the levels $\alpha_s$ and $\alpha_c$, the tolerances $\Delta$ and $\Delta_c$ and the durations $\delta$ and $\delta_c$, must be fixed before monitoring starts. If they were chosen from the data being monitored, for instance by cross validation on the observations available at time $u$, past estimates would change, and the frozen path would be lost. In applications, the parameters can be chosen based on earlier recordings, such as previous patients or previous training runs, or on a burn-in period that is excluded from monitoring.
	
	For $\delta > 0$, we use by default  $h_n = \tau_n = \tfrac{\delta}{2} (n/1000)^{-1/6}$ and $m_n = \lceil n^{1/3}\rceil$. The rate $n^{-1/6}$ satisfies Assumption~\ref{assump:seq_estimation} if $\chi>7/8$. For $n=1000$, the bandwidth equals $\delta/2$. Proportionality to $\delta$ adapts the smoothing to the time scale of stable intervals, and the factor $1/2$ balances the variance of the estimator against its bias at steep transitions, such as the end of a transient phase. The long-run variance is estimated as in Remark~\ref{rem:seq_variance}. For Procedure~2, we use the covering thresholds for a fixed reference, the spending thresholds with $F(v)=\alpha v/(1+v)$ otherwise, and $\phi_n=\Delta h_n/\delta=\tfrac{\Delta}{2}(n/1000)^{-1/6}$. Then, $\phi_n\to0$ and $\phi_n=\Oc(h_n)$, and $\sqrt{|\log h_n|}=o(r_n\phi_n)$ is equivalent to $\sqrt{|\log h_n|}=o(r_nh_n)$, which holds for the bandwidth rate $n^{-1/6}$ in both cases.
		
	For Procedure~1 and the covering thresholds of Procedure~2, the closed-end design enters through the critical value \eqref{eq:seq_c_n}. The covering bound $c_\delta$ grows with the number $(1-\gamma_n)/\delta$ of disjoint windows, and $\bar c_n$ with the exposure $W_n([\gamma_n,1])$ of the full observation period. The spending thresholds $\gamma_F(V)$ only depend on the exposure clock if $F$ does not depend on $n$, as for $F(v)=\alpha v/(1+v)$. The contact set, however, is defined by the band of half-width $\phi_n$ around the tolerance, and Theorem~\ref{thm:seq_spending} requires $\phi_n$ to dominate the maximal estimation error over the observation period, that is, $\sqrt{|\log h_n|}=o(r_n\phi_n)$. Like $\bar c_n/r_n$, this maximal error grows with the exposure of the period. In an open-end design, the half-width $\phi_n$ would therefore have to increase with elapsed time, which enlarges the contact set, the exposure clock and thus the spending thresholds over time.
\end{remark}

\section{Empirical Results} \label{sec:empirical}

\subsection{Simulation Study} \label{subsec:simulation}

We study the finite-sample behavior of Procedures~1-3 with respect to four questions. (i) Are false certifications of stability and false alarms controlled? (ii) How do power and delay depend on the sample size and on the margin $\Delta-d_\infty$? (iii) When does the localization of Procedure~2 pay off? (iv) How sensitive are the results to serial dependence, heteroscedasticity and the minimal duration?

\begin{figure}[t]
	\centering
	\includegraphics[width=\textwidth]{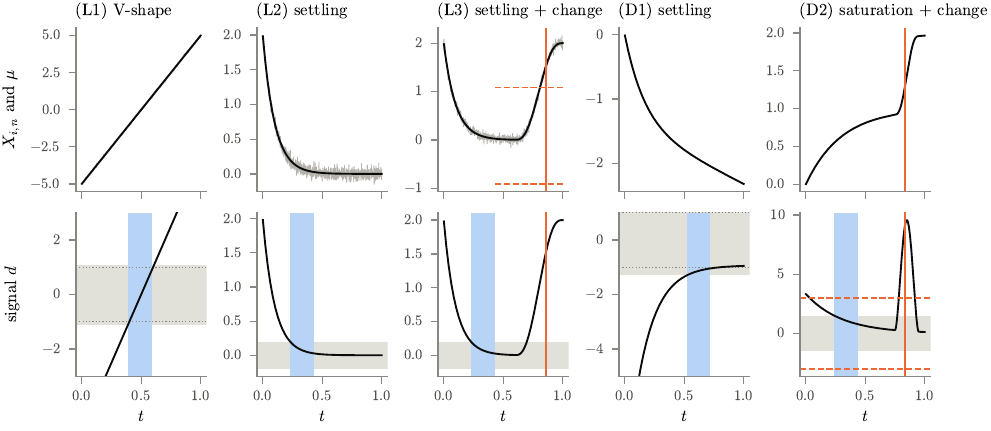}
	\caption{Simulation designs. Top: mean function $\mu$ (black) and a sample path (gray) for $n=1000$, i.i.d. errors and $v_0$. Bottom: signal $d$ (black), tolerance band for $\Delta=1.1$, $0.2$, $0.2$, $1.3$, $1.5$ (gray), first stable window for $\delta=0.2$ (blue) and $\pm d_\infty$ (dotted). Dashed: change tolerance $b\pm\Delta_c$ around the mean level $b=b(u_0-\delta)$ of $\mu$ on the first stable window (L3) and $\pm\Delta_c$ (D2); vertical line: earliest possible correct alarm.}
	\label{fig:sim_designs}
\end{figure}

\paragraph{Data generating processes.} We generate observations $X_{i,n}=\mu(i/n)+\psi\,v(i/n)\,\eta_{i,n}$, $i=1,\dots,n$, for $n\in\{500,1000,2000,5000\}$. Let $S(z)=z^3(10-15z+6z^2)$ for $z\in[0,1]$, with $S(z)=0$ for $z<0$ and $S(z)=1$ for $z>1$, denote a smooth step. We consider the five designs in Figure~\ref{fig:sim_designs}.

\begin{enumerate}
	\item[(L1)] $\mu(t)=(2t-1)/\delta$, level case with $g=0$, such that $d=\mu$. The minimax deviation $d_\infty=1$ is attained by the window centered at $1/2$, at whose end points $|d|$ crosses the tolerance linearly, as in Proposition~\ref{prop:seq_local}.
	\item[(L2)] $\mu(t)=2e^{-10t}$, level case with $g=0$. The signal settles towards zero, such that stable intervals exist for all tolerances, with onset $\tau_\Delta=\log(2/\Delta)/10$.
	\item[(L3)] $\mu(t)=2e^{-10t}+2S\{(t-0.6)/0.4\}$, that is, the level of (L2) increases smoothly by $2$ after stabilization, and relevant changes of type (C2) with $\Delta_c=1$ and $\delta_c=0.05$ are monitored.
	\item[(D1)] $\mu(t)=-\{ct+(1-c)(1-e^{-\kappa t})/\kappa\}/s_\delta$ with $c=0.1$, $\kappa=6$ and $s_\delta=c+(1-c)e^{-\kappa(1-\delta)}$, derivative case. The slope $|d(t)| = \{c+(1-c)e^{-\kappa t}\} / s_\delta$ decreases and, in contrast to (L1), approaches $d_\infty=|d(1-\delta)|=1$ slowly.
	\item[(D2)] $\mu(t)=1-e^{-t/0.3}+S\{(t-0.75)/0.2\}$, derivative case. The mean function saturates, before its level increases by $1$ with slopes of up to $9.6$, and relevant changes of type (C1) with $\Delta_c=3$ and $\delta_c=0.05$ are monitored. For $\delta=0.2$, the minimax deviation $d_\infty\approx0.52$ is attained by the window that ends shortly after the onset of the change.
\end{enumerate}

The noise level is $\psi=0.1$ in the level designs and $\psi=0.005$ in the derivative designs, reflecting the larger variance of the derivative estimator. The errors $(\eta_{i,n})$ have unit variance and are i.i.d.\ standard normal, Gaussian AR(1) or MA(1) with coefficient $0.5$. We also consider locally stationary errors $\eta_{i,n} = a(i/n)^{1/2}\eta_i^{(1)} + \{1-a(i/n)\}^{1/2}\eta_i^{(2)}$, where $\eta^{(1)}$ and $\eta^{(2)}$ are independent AR(1) processes with coefficients $0.5$ and $-0.5$ and with Gaussian and uniform innovations, respectively, and $a(t)=[1-\cos\{\pi(1-\cos(\pi t))/2\}]/2$ increases from $0$ to $1$. Their long-run variances $\sigma_\eta^2(t)$ equal $1$, $3$ and $1.8$, and increase from $1/3$ to $3$, respectively. The scale function is constant, $v_0(t)=1/2$, increasing, $v_1(t)=1/4+t/2$, nonmonotonic, $v_2(t) = 1/2 - \cos(2\pi t)/4$, or a step function with $v_3(t)=1/4$ for $t<1/2$ and $v_3(t)=3/4$ otherwise, which violates the Lipschitz continuity in Assumption~\ref{assump:seq_errors}. The local long-run variance of the errors is $\sigma^2(t)=\psi^2\,v^2(t)\,\sigma_\eta^2(t)$.

\paragraph{Procedures and performance measures.} All procedures use $\alpha=\alpha_s=\alpha_c=0.05$ and the default tuning parameters $h_n=\tau_n=(\delta/2)(n/1000)^{-1/6}$ and $m_n=\lceil n^{1/3}\rceil$ of Remark~\ref{rem:seq_tuning}, with second-order differences of block sums in the long-run variance estimator. P1 and P2 denote Procedure~1 with the critical value $\tilde c_n$ in \eqref{eq:seq_c_n} and Procedure~2 with the covering thresholds $\tilde c_n$ and $\varphi_n=\Delta h_n/\delta$, where $\tilde c_n=c_\delta$ in all settings, with $J_\delta=10$ for $\delta=0.2$ and $J_\delta=20$ for $\delta=0.1$. In (L3) and (D2), Procedure~3 starts at the respective stopping time for $\Delta=0.2$ and $\Delta=1.5$, respectively, at which stability is certified in almost all replications. In case (C1), it uses the covering bound of Section~\ref{subsec:seq_change}. Table~\ref{tab:sim_simulated} compares further calibrations, namely $\bar c_n$, the simulated critical value of Remark~\ref{rem:seq_simulation} (2000 Gaussian paths) and the spending thresholds with $F(v)=\alpha v/(1+v)$.

A certification ($\hat{u}_n\le1$) is false if the certified window is not stable, that is, if $M(\hat{t}_n)\ge\Delta$, such that every certification under $H_0$ is false. An alarm is false if $N(\hat{v}_n-\delta_c)\le\Delta_c$, where $N$ is computed with the baseline $b(\hat{t}_n)$ in case (C2). Delays of correct certifications and alarms are measured relative to the end $u_0$ of the first stable window and to the earliest possible correct alarm $v_n^\ast$, that is, the end of the first window $[t,t+\delta_c]$ with $t\ge\hat{u}_n$ and $N(t)>\Delta_c$, respectively. With $1000$ replications, the Monte Carlo standard error of a rate $p$ is $\{p(1-p)/1000\}^{1/2}$, that is, at most $1.6$ percentage points, and at most $0.7$ percentage points for rates below 5\%. Starting from the \textit{baseline} setting with $\delta=0.2$, i.i.d. errors and $v_0$, we vary one factor at a time for $n=1000$. Tables~\ref{tab:sim_ablation} and~\ref{tab:sim_ablation_errors} show, for each design, four tolerances in the transition of the certification rates in the baseline setting, including the boundary of $H_0$ in (L1) and (D1), whereas Figure~\ref{fig:sim_baseline} and Table~\ref{tab:sim_baseline} cover the full range. Further results are given in Appendix~\ref{app:appendix_empirical_results}. Since no existing method certifies stability with error control (Section~\ref{sec:intro}), we compare these calibrations rather than competing methods.

\begin{figure}[t]
	\centering
	\includegraphics[width=\textwidth]{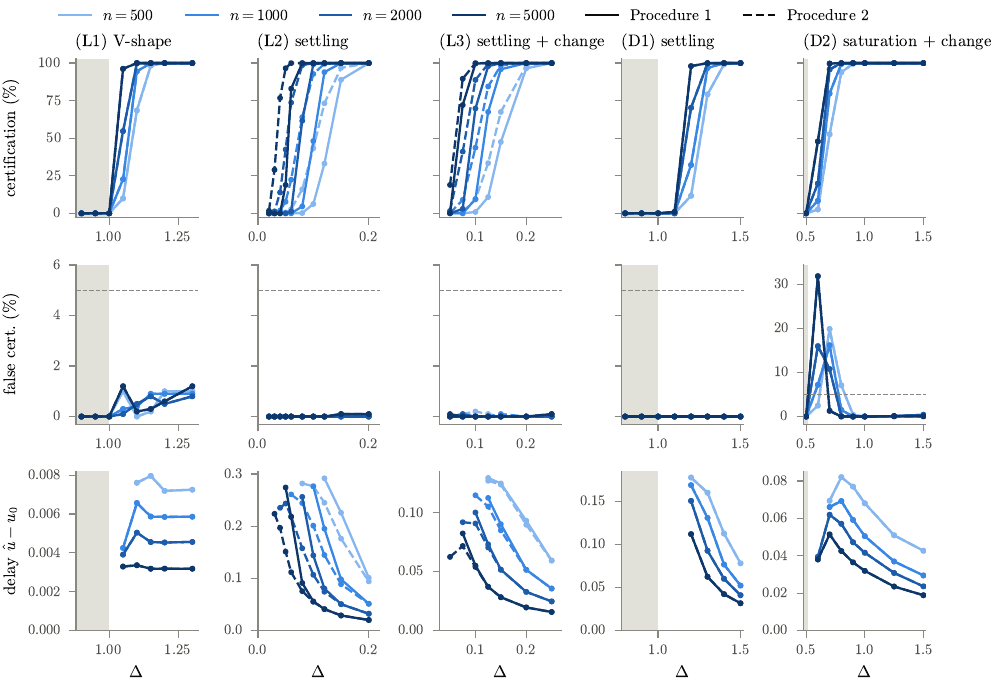}
	\caption{Baseline setting: certification rates (top), false certification rates (middle) and average delays of correct certifications (bottom) of Procedures~1 (solid) and 2 (dashed) for $n=500$, $1000$, $2000$, $5000$ (light to dark). Shaded: null hypothesis; gray dashed line: $\alpha$. Delays are shown for certification rates of at least $10\%$. In (D2), the false certification rates are shown on a larger scale.}	
	\label{fig:sim_baseline}
\end{figure}

\paragraph{Error control.} Under $H_0$, both procedures certified a window in at most 0.2\% of the replications (rows marked by $\dagger$ in Tables~\ref{tab:sim_ablation} and \ref{tab:sim_baseline}-\ref{tab:sim_simulated}). This conservativeness stems from the worst-case calibration. The critical value $c_\delta$ allows for $J_\delta$ well-separated contacts, whereas a false certification at the boundary of $H_0$ in (L1) and (D1) requires an exceedance at the one or two points at which $|d|$ attains the tolerance. Under the alternative, false alarms remained below 1\% and false certifications below 2.5\% in all designs except (D2), with the largest rates for serially dependent errors, for which $\hat\sigma_n$ is biased downwards (Figure~\ref{fig:sim_baseline} and Tables~\ref{tab:sim_changes} and~\ref{tab:sim_errors}). In (D2), false certifications exceed the level for tolerances close to $d_\infty$, with rates of up to 20.2\% for $n=1000$ (Table~\ref{tab:sim_errors}). For these tolerances, all stable windows end before or shortly after the onset of the steep increase of the slope. The falsely certified windows start slightly later, such that the slope already exceeds the tolerance at their end. Hence, these certifications are not premature, but the certified windows are not stable. Since $\hat d_n(s)$ is based on observations from $[s-h_n,s]$, it reveals the increase only with a lag. Relative to the standard deviation of $\hat d_n$, the resulting bias vanishes only at the rate $n^{-1/12}$ for the default bandwidth. For $\Delta=0.6$, the false certification rates therefore even increase with $n$ in the range considered, as the narrowing confidence band admits more windows that end shortly after the onset (Figure~\ref{fig:sim_baseline}). The two-sided estimators of Remark~\ref{rem:seq_two_sided} avoid this lag at the cost of a decision lag.

\paragraph{Power and delay.} Certification rates increase with $n$ and with the margin $\Delta-d_\infty$, and delays decrease with $n$ (Figure~\ref{fig:sim_baseline}). The derivative case requires larger relative margins, owing to the slower rate $r_n=(nh_n^3)^{1/2}$ and, in (D1), to the slow approach of $|d|$ to $d_\infty$, which postpones stable windows with small margins towards the end of the observation period. In (L3) and (D2), the change ends the stable period, such that small tolerances must be certified within a short time. For instance, Procedure~2 certifies stability for $\Delta=0.1$ in 43.7\% of the replications in (L3), compared to 92.8\% in (L2) (Table~\ref{tab:sim_ablation}).

\paragraph{Localization.} Procedure~2 certifies every window that Procedure~1 certifies. In (L1) and (D1), both procedures attain the same rates, since the binding constraints lie at the contacts, which both check with $\tilde c_n$, and in (D2), they differ noticeably only for $\delta=0.1$ (Table~\ref{tab:sim_ablation_errors}). If $|d|$ settles well below a small tolerance, as in (L2) and (L3), Procedure~2 is considerably more powerful, for instance with certification rates of 92.8\% compared to 48.1\% for $\Delta=0.1$ in (L2) (Table~\ref{tab:sim_ablation}). Procedure~2 need not check points with $|\hat d_n|<\Delta-\phi_n$, whereas Procedure~1 requires $|\hat d_n| + \tilde c_n\|K^*\|_2 \hat\sigma_n/r_n < \Delta$ on the whole window. This margin does not depend on $\Delta$ and therefore takes up a large share of small tolerances. The spending thresholds exceed $\tilde c_n$ from the first contact on, since $\gamma_F(1)>c_\delta$ (Remark~\ref{rem:seq_spending}), and certify less often, most notably in (L1), (D1) and (D2) (Table~\ref{tab:sim_simulated}). In (D1), $[\Delta-\phi_n,\Delta+\phi_n]$ contains $d_\infty=1$ for all tolerances and sample sizes considered, such that the estimated contact set covers the remaining observation period once $|\hat d_n| < \Delta + \phi_n$. The exposure clock then grows like $W_n$, and the spending thresholds certify in 57.1\% instead of 96.7\% of the replications for $\Delta=1.3$. 

\begingroup
\renewcommand{\arraystretch}{0.95}
\begin{table}[htb]
	\centering
	\small
	\setlength{\tabcolsep}{4pt}
	\caption{Certification rates (in \%) for $n=1000$ in the baseline setting and with locally stationary errors or the scale functions $v_1$ (increasing), $v_2$ (nonmonotonic) and $v_3$ (step). Tolerances marked by $\dagger$ belong to the null hypothesis.}
	\label{tab:sim_ablation}
	\begin{tabular}{lcccccccccc}
		\toprule
		& \multicolumn{2}{c}{baseline} & \multicolumn{2}{c}{loc.\ stat.} & \multicolumn{2}{c}{increasing} & \multicolumn{2}{c}{nonmonot.} & \multicolumn{2}{c}{step} \\
		\cmidrule(lr){2-3}\cmidrule(lr){4-5}\cmidrule(lr){6-7}\cmidrule(lr){8-9}\cmidrule(lr){10-11}
		$\Delta$ & P1 & P2 & P1 & P2 & P1 & P2 & P1 & P2 & P1 & P2 \\
		\midrule
		\multicolumn{11}{l}{\textit{(L1) V-shape}} \\
		1.00$^\dagger$ & 0.0 & 0.0 & 0.1 & 0.1 & 0.0 & 0.0 & 0.1 & 0.1 & 0.0 & 0.0 \\
		1.05 & 22.7 & 22.7 & 23.7 & 23.7 & 32.5 & 32.5 & 9.8 & 9.8 & 28.1 & 28.1 \\
		1.10 & 94.5 & 94.5 & 90.9 & 90.9 & 97.2 & 97.2 & 65.3 & 65.3 & 92.6 & 92.6 \\
		1.15 & 100.0 & 100.0 & 99.9 & 99.9 & 100.0 & 100.0 & 98.5 & 98.5 & 100.0 & 100.0 \\
		\addlinespace
		\multicolumn{11}{l}{\textit{(L2) settling}} \\
		0.06 & 0.0 & 22.4 & 0.0 & 0.8 & 0.0 & 8.3 & 0.2 & 30.0 & 0.0 & 3.3 \\
		0.08 & 4.6 & 64.0 & 0.0 & 11.2 & 0.5 & 40.4 & 12.3 & 67.4 & 7.9 & 35.1 \\
		0.10 & 48.1 & 92.8 & 3.6 & 40.6 & 23.2 & 82.0 & 53.1 & 92.5 & 69.9 & 84.7 \\
		0.12 & 94.0 & 99.5 & 36.0 & 77.5 & 78.9 & 97.6 & 87.3 & 99.0 & 97.6 & 99.3 \\
		\addlinespace
		\multicolumn{11}{l}{\textit{(L3) settling and change}} \\
		0.075 & 0.0 & 9.0 & 0.0 & 1.7 & 0.1 & 8.2 & 0.0 & 1.0 & 1.4 & 16.4 \\
		0.10 & 9.5 & 43.7 & 2.1 & 17.4 & 15.2 & 49.3 & 0.0 & 10.7 & 66.1 & 77.3 \\
		0.125 & 67.5 & 84.4 & 39.0 & 62.0 & 74.3 & 87.2 & 2.2 & 32.4 & 98.8 & 99.2 \\
		0.15 & 95.9 & 98.5 & 90.1 & 93.5 & 98.3 & 98.9 & 25.5 & 63.4 & 100.0 & 100.0 \\
		\addlinespace
		\multicolumn{11}{l}{\textit{(D1) settling}} \\
		1.00$^\dagger$ & 0.0 & 0.0 & 0.0 & 0.0 & 0.0 & 0.0 & 0.0 & 0.0 & 0.0 & 0.0 \\
		1.20 & 32.2 & 32.2 & 0.3 & 0.3 & 2.1 & 2.1 & 58.1 & 58.1 & 0.1 & 0.1 \\
		1.30 & 96.7 & 96.7 & 23.2 & 23.2 & 70.7 & 70.7 & 98.0 & 98.0 & 29.0 & 29.0 \\
		1.40 & 100.0 & 100.0 & 84.0 & 84.0 & 99.7 & 99.7 & 100.0 & 100.0 & 89.0 & 89.0 \\
		
		\addlinespace
		\multicolumn{11}{l}{\textit{(D2) saturation and change}} \\
		0.60 & 8.4 & 8.4 & 0.9 & 0.9 & 4.6 & 4.6 & 0.3 & 0.3 & 0.2 & 0.2 \\
		0.70 & 79.8 & 79.8 & 30.6 & 30.7 & 74.3 & 74.3 & 19.6 & 19.6 & 18.0 & 18.0 \\
		0.80 & 99.4 & 99.4 & 84.6 & 84.6 & 99.3 & 99.3 & 72.4 & 72.4 & 75.4 & 75.4 \\
		0.90 & 100.0 & 100.0 & 99.1 & 99.1 & 100.0 & 100.0 & 97.1 & 97.1 & 97.9 & 97.9 \\
		\bottomrule
	\end{tabular}
\end{table}
\endgroup

\paragraph{Dependence, heteroscedasticity and minimal duration.} These factors mainly affect the power, which is governed by the local long-run variance $\sigma^2(t)$ in the region where stable windows can first be certified (Tables~\ref{tab:sim_ablation} and~\ref{tab:sim_ablation_errors}). For instance, $v_2$ exceeds $v_0$ in the middle of the observation period, which contains the contact points in (L1) and the stable windows in (L3) and (D2), and reduces the certification rates in these designs. In contrast, $v_3$ increases them in (L3), whose first stable windows lie mostly before its jump at $t=1/2$. In (D1), whose stable windows lie in the second half of the observation period, the locally stationary errors and the scale functions $v_1$ and $v_3$ reduce the certification rates substantially, whereas $v_2<v_0$ on $(3/4,1]$ increases them. AR(1) and MA(1) errors reduce the certification rates according to their long-run variances. Outside (D2), neither the delayed adaptation of $\hat\sigma_n$ to the jump of $v_3$, by about $\tau_n+3m_n/n$, nor its downward bias of order $m_n^{-1}$ for positively correlated errors compromised the error control (Table~\ref{tab:sim_errors}). Halving $\delta$ halves the bandwidths, which doubles the variance of $\hat d_n$ in the level case and multiplies it by 8 in the derivative case. Accordingly, the certification rates decrease, most notably in (D1) and (D2), whereas Procedure~2 loses much less power than Procedure~1 in (L2) and (L3).

\begin{table}[htb]
	\centering
	\small
	\setlength{\tabcolsep}{4pt}
	\caption{Alarm and false alarm rates (in \%) and average delays $\hat{v}_n-v_n^\ast$ of correct alarms, for Procedure~3 in the baseline setting, started at the stopping time of P1 or P2.}
	\label{tab:sim_changes}
	\begin{tabular}{lcccccccc}
		\toprule
		& \multicolumn{2}{c}{$n=500$} & \multicolumn{2}{c}{$n=1000$} & \multicolumn{2}{c}{$n=2000$} & \multicolumn{2}{c}{$n=5000$} \\
		\cmidrule(lr){2-3}\cmidrule(lr){4-5}\cmidrule(lr){6-7}\cmidrule(lr){8-9}
		& P1 & P2 & P1 & P2 & P1 & P2 & P1 & P2 \\
		\midrule
		\multicolumn{9}{l}{\textit{(L3) settling and change, $\Delta=0.2$}} \\
		alarm rate & 96.5 & 98.3 & 100.0 & 100.0 & 100.0 & 100.0 & 100.0 & 100.0 \\
		false alarm rate & 0.0 & 0.0 & 0.3 & 0.3 & 0.4 & 0.4 & 0.3 & 0.3 \\
		delay of correct alarms & 0.011 & 0.011 & 0.008 & 0.008 & 0.006 & 0.006 & 0.004 & 0.004 \\
		\addlinespace
		\multicolumn{9}{l}{\textit{(D2) saturation and change, $\Delta=1.5$}} \\
		alarm rate & 100.0 & 100.0 & 100.0 & 100.0 & 100.0 & 100.0 & 100.0 & 100.0 \\
		false alarm rate & 0.0 & 0.0 & 0.0 & 0.0 & 0.0 & 0.0 & 0.0 & 0.0 \\
		delay of correct alarms & 0.028 & 0.028 & 0.023 & 0.023 & 0.020 & 0.020 & 0.015 & 0.015 \\
		\bottomrule
	\end{tabular}
\end{table}

\paragraph{Relevant changes.} In (L3) and (D2), every certification was followed by an alarm, as the alarm rates in Table~\ref{tab:sim_changes} coincide with the certification rates in Table~\ref{tab:sim_baseline}, and false alarms were rare (Tables~\ref{tab:sim_changes} and \ref{tab:sim_errors}). The delays of correct alarms decrease with $n$ and are longer in (D2), in line with the slower rate of the derivative estimator.

\paragraph{Critical values.} The simulated critical value of Remark~\ref{rem:seq_simulation} increases the certification rates of Procedure~1 with $\bar c_n$ by at most 2.5 percentage points, without certifications under $H_0$ (Table~\ref{tab:sim_simulated}). Hence, the Rice bound in Lemma~\ref{lem:seq_rice} is nearly sharp, and $\bar c_n$ can be used without simulations. The covering bound has a much larger effect, for instance from 5.1\% to 22.7\% for $\Delta=1.05$ in (L1) and from 7.5\% to 48.1\% for $\Delta=0.1$ in (L2), for $n=1000$.

\paragraph{Summary.} Both procedures control false certifications and false alarms conservatively, unless a short stable period ends with a change that is steep relative to the bandwidth, as in (D2) for tolerances close to $d_\infty$. Their power is driven by the margin $\Delta-d_\infty$, relative to the local long-run variance and the rate of the estimator. Procedure~2 certifies whenever Procedure~1 does, and considerably more often if the signal settles well within a narrow tolerance band. Relevant changes after stabilization are detected reliably and with short delays.

\subsection{Application: Start-up of a Batch Distillation Column} \label{subsec:application}

We illustrate the procedures with data of \citet{arweiler2026}, who recorded $119$ experiments on a laboratory-scale batch distillation column with three mixtures every second. The data are publicly available under a CC BY 4.0 license \citep{arweiler2025data}.

\begin{figure}[t]
	\centering
	\includegraphics[width=\textwidth]{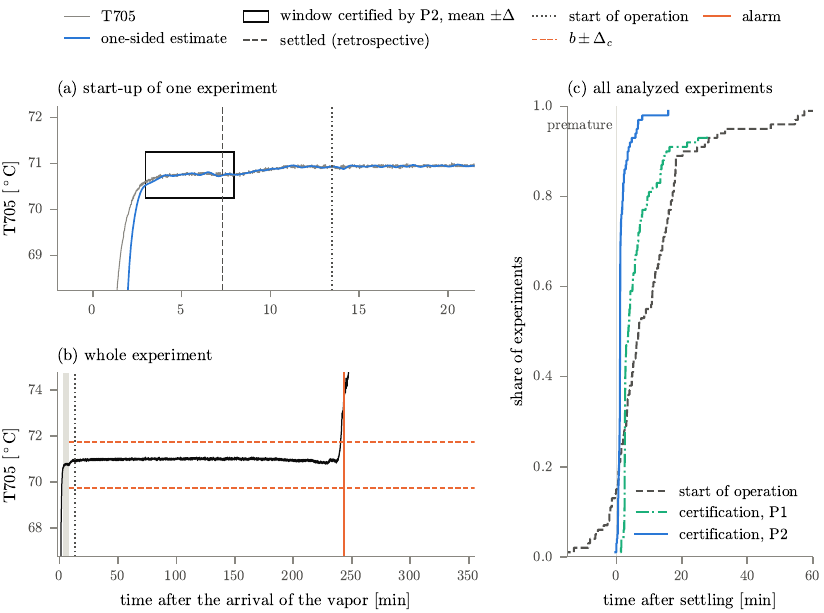}
	\caption{Batch distillation, $\Delta=0.5$\,K: (a) start-up and (b) whole course of one experiment with the 1-butanol mixture; (c) empirical distribution functions of the decision times relative to the settling time for all experiments.}
	\label{fig:distillation}
\end{figure}

In each experiment, a liquid mixture is heated in a vessel at the bottom of a vertical column, and its vapor rises through the column and is condensed at the top. Initially, all condensate flows back into the column. When the vapor reaches the top, the temperature there jumps from room temperature to the boiling temperature of the most volatile components, that is, those with the lowest boiling points, and then settles (Figure~\ref{fig:distillation}(a)). The operators then start to withdraw part of the condensate as product, called distillate, which ends the start-up. According to \citet[Section~3.1]{arweiler2026}, they do so ``when the temperatures in the distillation column stop shifting significantly over time''. In the subsequent operation phase, perturbations of $2$ to $20$\,min are induced in many experiments, and the top temperature rises again when the most volatile component is depleted (Figure~\ref{fig:distillation}(b)). We certify the stability of the top temperature (sensor T705), which reflects the composition of the distillate, and compare the certification with the operators' start.

\paragraph{Setup.} We monitor T705 from the arrival of the vapor at the top, that is, from the first time T705 exceeds the median of the preceding minute by more than $5$\,K, over a closed horizon of $8$\,h ($n=28\,800$). After excluding experiments with gaps or interpolated outages of the recording and two experiments without such a jump, $100$ experiments remain. As the temperature level after the start-up is unknown, we use the level case with the window mean as reference. A window $I$ of length $\delta$ is stable if $|\mu(s)-g_I| < \Delta$ for all $s\in I$, where $g_I$ is the mean of $\mu$ on $I$. We estimate $g_I$ by the mean of the observations in $I$. Since a point may lie above the reference of one window and below that of another, both tails are calibrated, and Lemma~\ref{lem:seq_covering} does not apply (Remark~\ref{rem:window_reference}). Procedure~1 uses $\bar c_n$, and Procedure~2 uses the spending thresholds of Remark~\ref{rem:window_reference} on the union of the contact sets of all admissible windows. Given the measurement uncertainty of $0.1$\,K, we choose $\Delta_c=1$\,K (case (C2)) and $\delta_c=2$\,min, the shortest perturbation, as well as $\Delta=\Delta_c/2=0.5$\,K and $\delta=5$\,min, such that the temperature varies by less than a relevant change within a stable interval. All other parameters are as in Section~\ref{subsec:simulation}.

\paragraph{Evaluation.} We determine retrospectively when the column has settled, that is, the end of the first window of length $\delta$ on which the smoothed temperature (centered one-minute moving average) stays within $\pm\Delta$ of its window mean. A start of the operators before this time is premature, and so is a certification of a window on which the smoothed temperature leaves $\pm\Delta$. Unlike the procedures, this retrospective criterion uses future observations and requires no confidence band. The comparison with the operators is illustrative rather than a benchmark. The operators judge several temperatures, some of which settle later than T705, whereas premature decisions are defined by our own stability criterion, which favors the procedures.

\paragraph{Results.} The operators' starts vary considerably (Table~\ref{tab:distillation} and Figure~\ref{fig:distillation}(c)). They often wait long after the column has settled, but start prematurely in $15$ of the $100$ experiments. Both procedures certify nearly all experiments shortly after the column has settled, and only one (P1) and three (P2) certifications are premature, in line with $\alpha=0.05$. Procedure~2 certifies earlier than Procedure~1, which uses $\bar c_n$ here, since it need not check points well inside the tolerance. In the 1-butanol and ethanol mixtures, it certifies before the operators in most experiments, for instance after a median of $8.0$ instead of $17.8$\,min in the 1-butanol mixture. In the acetone mixture, where the operators start early and often prematurely, it certifies at about the same time. After the certification, Procedure~3 detects relevant changes in many experiments, for instance when the most volatile component is depleted (Figure~\ref{fig:distillation}(b)). Results for $\Delta=0.25$\,K are given in Appendix~\ref{app:distillation}.

\begin{table}[t]
	\centering
	\small
	\caption{Batch distillation, $\Delta=0.5$\,K: numbers of decisions (start of the operation phase or certification), median decision times in min after the arrival of the vapor, and numbers of certifications before the operators' start, of premature decisions and of relevant changes after the certification.}
	\label{tab:distillation}
	\begin{tabular}{lccccc}
		\toprule
		& Decisions & Time & Earlier & Premature & Changes \\
		\midrule
		\multicolumn{6}{l}{\textit{1-butanol + 2-propanol + water}} \\
		Operators & 75 & 17.8 & -- & 9 & -- \\
		P1 & 72 & 10.5 & 49 & 1 & 27 \\
		P2 & 74 & 8.0 & 63 & 2 & 33 \\
		\addlinespace
		\multicolumn{6}{l}{\textit{acetone + 1-butanol + methanol}} \\
		Operators & 21 & 9.3 & -- & 5 & -- \\
		P1 & 18 & 14.0 & 3 & 0 & 11 \\
		P2 & 21 & 10.2 & 10 & 1 & 17 \\
		\addlinespace
		\multicolumn{6}{l}{\textit{ethanol + 2-propanol}} \\
		Operators & 4 & 29.2 & -- & 1 & -- \\
		P1 & 4 & 12.5 & 3 & 0 & 1 \\
		P2 & 4 & 8.0 & 3 & 0 & 1 \\
		\bottomrule
	\end{tabular}
\end{table}

\paragraph{Code availability.} Python code reproducing all results is available at \url{https://github.com/FlorianHeinrichs/SequentialStableIntervalDetection}.

\paragraph{Declaration of generative AI use.} The author used Claude Opus 5.5 (Anthropic) to improve the language, to suggest additional references, to develop Python code for the simulation study, the data application and the figures, and to double-check the proofs. The author checked all AI-generated content, in particular the suggested references and the code, and takes full responsibility for the content of this article.
	
\bibliography{bibliography}

\newpage
\appendix

 \section{Proofs} \label{sec:proof}

\paragraph{Proof of Lemma~\ref{lem:seq_rice}.}
The process $X$ is centered, stationary and has unit variance. Since $K^*$ has a Lipschitz continuous derivative, $X$ admits a version with continuously differentiable paths, whose derivative $X'(v)=-\|K^*\|_2^{-1}\int_\R(K^*)'(x-v)\diff B_x$ satisfies $\var(X'(0))=\Lambda^2$. Moreover, $X(v)$ and $X'(v)$ are jointly Gaussian with $ 2 \cov(X(v),X'(v))= \partial_v \var(X(v)) =0$, since $X$ has constant variance. Hence, $X'(v)$ is independent of $X(v)$ for every $v$.

First, let $c$ be a nondecreasing step function. If $X(s/h)<-c(s)$ for some $s\in I$, then either $X(a/h)<-c(a)$, or the path $s\mapsto X(s/h)$ crosses the boundary $-c$ downwards in $(a,b]$. At the jumps of $c$, the boundary moves downwards, so that no crossing can occur there. On each interval of constancy, Rice's formula 
\citep[see, e.\,g.,][Theorem 3.2]{azais2009} shows that the expected number of (up- and down-)crossings of the level $-c$ equals $\frac{\Lambda}{\pi h}\exp(-c^2/2)$ times the length of the interval. By symmetry, the corresponding factor for downcrossings is $\frac{\Lambda}{2\pi h}\exp(-c^2/2)$. Summing up and applying Markov's inequality yields the claim. For a general nondecreasing $c$, approximate $c$ from below by nondecreasing step functions $c_m\uparrow c$ at $a$ and at every continuity point of $c$. The event on the left-hand side is contained in the corresponding events for $c_m$, and monotone convergence yields the claim. \hfill$\square$

\paragraph{Proof of Lemma~\ref{lem:seq_sign}.} 
For $s\in A^+$ and $t\in A^-$, the random variables $X(s/h)$ and $X(t/h)$ depend on the increments of $B$ on the disjoint intervals $[s/h-1,s/h]$ and $[t/h-1,t/h]$. Since $|s-t|>h$ for all $s\in A^+$ and $t\in A^-$, the unions of these intervals over $s\in A^+$ and over $t\in A^-$ are disjoint. Hence, the processes $(X(s/h))_{s\in A^+}$ and $(X(t/h))_{t\in A^-}$ are independent. Since $X$ is a centered Gaussian process, $(-X(t/h))_{t\in A^-}$ has the same distribution as $(X(t/h))_{t\in A^-}$. Consequently, the joint distribution of $\big((X(s/h))_{s\in A^+},(-X(t/h))_{t\in A^-}\big)$ coincides with that of $\big((X(s/h))_{s\in A^+},(X(t/h))_{t\in A^-}\big)$, and the claim follows. \hfill$\square$

\paragraph{Proof of Lemma~\ref{lem:seq_covering}.}
Let $t_1=\min\Tc$ and, recursively, $p_k = \max(C \cap [t_k,t_k+\delta])$ and $t_{k+1} = \min\{t\in\Tc: t>p_k\}$, as long as this set is non-empty. Since $\Tc$ is finite, this yields finitely many points $p_1 < \dots < p_J$. Every $t\in\Tc$ with $t_k \le t \le p_k$ satisfies $t \le p_k \le t_k + \delta \le t+\delta$, and no $t\in\Tc$ lies in $(p_k, t_{k+1})$. Hence, every window contains some $p_k$. Since $C \cap (p_{k+1}, t_{k+1}+\delta] = \emptyset$ and $p_{k+2} \ge t_{k+2} >p_{k+1}$, we have $p_{k+2} > t_{k+1} + \delta > p_k + \delta$. As $p_1, p_2 \ge \gamma_n$, induction yields $p_{2j+1} > \gamma_n + j\delta$ and $p_{2j+2} > \gamma_n + j\delta$ for $j \ge 1$. Since $p_J \le 1$, we obtain $J \le 2\lceil(1-\gamma_n)/\delta\rceil$. \hfill$\square$

\paragraph{Proof of Lemma~\ref{lem:seq_revelation}.}
Since $s\in\hat\Ec_u(\phi_n)$, there is $t\in\hat\Wc(\phi_n)$ with $t\le u-\delta$ and $t\le s\le t+\delta$. If $t\le x$, then $x\in[t,t+\delta]$, and hence $x\in\hat\Ec_u(\phi_n)$. If $t>x$, note that $x\in\hat\Ec(\phi_n)$ implies the existence of some $t'\in\hat\Wc(\phi_n)$ with $t'\le x\le t'+\delta$. Since $t'\le x<t\le u-\delta$, again $x\in\hat\Ec_u(\phi_n)$. \hfill$\square$

\paragraph{Preliminaries.}
Let $Z_n(s)=r_n\sgn(d(s))\{\hat d_n(s)-d(s)\}/(\|K^*\|_2\hat\sigma_n(s))$. We use the following facts.

\begin{enumerate}
	\item[(P1)] \textit{Uniform consistency.} We have $\eps_n:=\sup_{s\in[\gamma_n,1]}|\hat d_n(s)-d(s)|=\Oc_\pr(\sqrt{|\log h_n|}/r_n)$. This follows from (P2) below, since $\sup_{s\in[\gamma_n,1]} |X(s/h_n)| \le 2 |\log h_n|^{1/2}$ with probability converging to one, by Lemma~\ref{lem:seq_rice}, applied to $X$ and $-X$ with the constant threshold $2|\log h_n|^{1/2}$, and since $\sup_{s\in[\gamma_n,1]}\hat\sigma_n(s)=\Oc_\pr(1)$ by Assumptions~\ref{assump:seq_errors} and~\ref{assump:seq_estimation}. In particular, $\sgn(\hat d_n)=\sgn(d)$ on $\{|d|\ge\Delta/2\}\cap[\gamma_n,1]$ with probability converging to one.
	
	\item[(P2)] \textit{Gaussian coupling.} On a suitable probability space,
	\begin{equation*}
		\sup_{s\in[\gamma_n,1]}\bigg|\frac{r_n\{\hat d_n(s)-d(s)\}}{\|K^*\|_2\hat\sigma_n(s)}-X(s/h_n)\bigg| = o_\pr\big(|\log h_n|^{-1/2}\big).
	\end{equation*}
	By Corollary~2 of \citet{wu2011}, applied with $p=4$, Assumption~\ref{assump:seq_errors} implies that, on a suitable probability space, there are independent standard normal random variables $V_1,V_2,\dots$ with
	\begin{equation}\label{eq:seq_gauss_approx}
		\max_{1 \le k\le n} \bigg|\sum_{i=1}^k \eps_{i,n} - \sigma(i/n)V_i \bigg| =\Oc_\pr(\xi_n).
	\end{equation}
	Up to negligible terms, $\hat\beta_{j,n}(s)$ is linear in the observations with weights $(nh_n^{1+j})^{-1}K_j^*((i/n-s)/h_n)$, where $j=0$ in the level and $j=1$ in the derivative case. Hence, the stochastic part of $r_n\{\hat d_n(s)-d(s)\}$ is $(nh_n)^{-1/2}\sum_{i\le ns}K^*((i/n-s)/h_n)\eps_{i,n}$. As in the proof of (A.7) in \citet{bucher2021}, summation by parts and \eqref{eq:seq_gauss_approx} allow to replace $\eps_{i,n}$ by $\sigma(i/n)V_i$ at the cost $\Oc_\pr(\xi_n(nh_n)^{-1/2})$, uniformly in $s$, since $K^*$ has bounded variation. Replacing $\sigma(i/n)$ by $\sigma(s)$ costs $\Oc_\pr(h_n|\log h_n|^{1/2})$ by Lipschitz continuity of $\sigma$. By self-similarity of $B$, the resulting sums of independent Gaussian random variables are approximated by $\|K^*\|_2\sigma(s)X(s/h_n)$, up to a negligible error, as in the proof of Theorem~2 in \citet{stableinterval_main}. The bias is of order $\Oc(r_nh_n^q)$ and, in the level case, the estimation of $g$ costs $r_n\sup_s|\hat g_n(s)-g(s)| = o_\pr(|\log h_n|^{-1/2})$. By Assumption~\ref{assump:seq_estimation} and $h_n|\log h_n| \to 0$, all these terms are $o_\pr(|\log h_n|^{-1/2})$. Replacing $\sigma$ by $\hat\sigma_n$ costs $o_\pr(|\log h_n|^{-1/2})$ by Assumption~\ref{assump:seq_estimation}, since $\sup_{s\in[\gamma_n,1]}|X(s/h_n)| = \Oc_\pr(\sqrt{|\log h_n|})$ by Lemma~\ref{lem:seq_rice}. Consequently, $Z_n(s)=\sgn(d(s))X(s/h_n) + o_\pr(|\log h_n|^{-1/2})$, uniformly in $s\in[\gamma_n,1]$ with $d(s)\neq0$.
	
	For deterministic thresholds $c_n=\Oc(\sqrt{|\log h_n|})$, the bounds of Lemmas~\ref{lem:seq_rice} and \ref{lem:seq_sign} therefore apply to $Z_n$, up to a factor $1+o(1)$ and an additive term $o(1)$. More precisely, replacing $c_n$ by $c_n-\zeta_n$, where $\zeta_n=o(|\log h_n|^{-1/2})$ bounds the coupling error, multiplies $e^{-c_n^2/2}$ by at most $e^{c_n\zeta_n}$, which is $1+o(1)$ uniformly over thresholds $c_n\le C_0\sqrt{|\log h_n|}$, and similarly for $\bar\Phi$. Thresholds exceeding $C_0\sqrt{|\log h_n|}$, for some $C_0>\sqrt2$, can be truncated at this value. Truncation enlarges the event, but adds at most $\Oc(h_n^{C_0^2/2-1})+L\,\bar\Phi(C_0\sqrt{|\log h_n|}-\zeta_n)=o(1)$ to the bound, where $L=\Oc(h_n^{-1})$ is the number of components.
	
	\item[(P3)] \emph{Localization.} Let $s\in[\gamma_n,1]$ with $|d(s)|\ge\Delta$. On the event in (P1), on which $\sgn(\hat d_n)=\sgn(d)$ on $\{|d|\ge\Delta/2\} \cap [\gamma_n,1]$,
	\begin{equation*}
		\hat T_n(s)=\frac{r_n\{|d(s)|-\Delta\}}{\|K^*\|_2\hat\sigma_n(s)}+Z_n(s)\ge Z_n(s).
	\end{equation*}
	Hence, if $\hat T_n(s)<-c(s)$ for a threshold $c(s)$, then $Z_n(s)<-c(s)$. For a window with $M(t)\ge\Delta$, we write $s_t$ for a point in $[t,t+\delta]$ with $|d(s_t)|=M(t)$.
\end{enumerate}

\paragraph{Proof of Theorem~\ref{thm:seq_conservative}.}
(i) Suppose that some $t\in\hat{\Cc}_n$ satisfies $M(t)\ge\Delta$, and let $R = \{s\in[\gamma_n,1]: |d(s)|\ge\Delta\}$. By (P3), $Z_n(s)<-\tilde c_n$ for all $s\in R\cap[t,t+\delta]$, on the event in (P1). If $\tilde c_n = c_\delta$, apply Lemma~\ref{lem:seq_covering} with $C=R$ and $\Tc=\{t\in\Tc_n: M(t)\ge\Delta\}$. A false certification then requires $Z_n(p_k)<-c_\delta$ for one of the $J \le J_\delta$ points $p_k$, which do not depend on the data. By (P2), each of these events has probability at most $\bar\Phi(c_\delta) + o(1)$, such that the probability of a false certification is at most $J_\delta \bar\Phi(c_\delta) + o(1) = \alpha + o(1)$. 

If $\tilde c_n=\bar c_n$, we have $Z_n(s_t) < -\bar c_n$ with $s_t\in R$. Let $R^\pm=\{s\in R:\pm d(s)>0\}$. Points of $R^+$ and $R^-$ are at least $2\Delta/L_d$ apart, which exceeds $h_n$ for all large $n$. By (P2), Lemma~\ref{lem:seq_sign} with $A^\pm=R^\pm$ and Lemma~\ref{lem:seq_rice} with constant threshold on $[\gamma_n,1]$,
\begin{align*}
	\pr\big(\exists s \in R: Z_n(s)<-\bar c_n\big)
	& \le (1+o(1))\Big\{\bar\Phi(\bar c_n)+W_n([\gamma_n,1])\,e^{-\bar c_n^2/2}\Big\}+o(1) \\
	& \le (1+o(1))\big(1+W_n([\gamma_n,1])\big)e^{-\bar c_n^2/2}+o(1),
\end{align*}
where we used $\bar\Phi(x)\le e^{-x^2/2}$, for $x\ge0$. By \eqref{eq:seq_c_bar}, the right-hand side equals $\alpha+o(1)$. The second statement in (i) follows since $\hat{t}_n\in\hat{\Cc}_n$ on $\{\hat{u}_n\le1\}$.

(ii) If $M(0)<\Delta$, then $u_0=\delta<\gamma_n+\delta\le\hat{u}_n$. Otherwise, every window with $t\le u_0-\delta$ satisfies $M(t)\ge\Delta$. The event $\{\hat{u}_n\le u_0\}$ requires the certification of such a window and is therefore contained in the complement of the event in (i).

(iii) Let $M(t)<\Delta-\kappa$ for some $\kappa>0$. By (P1), 
\begin{equation*}
	\sup_{s\in[t,t+\delta]}\hat T_n(s)\le-\frac{r_n\kappa}{\|K^*\|_2\sup_s\hat\sigma_n(s)}+\Oc_\pr(\sqrt{|\log h_n|}),
\end{equation*}
which is smaller than $-\bar c_n \le -\tilde c_n$ with probability converging to one, since $\bar c_n = \Oc(\sqrt{|\log h_n|})$. If $d_\infty<\Delta$, continuity of $M$ and $\gamma_n\to0$ ensure that such windows exist in $\Tc_n$ for all large $n$. For the second statement, let $\eps>0$. By assumption, some $t_\eps\in[\tau_\Delta,\tau_\Delta+\eps]$ satisfies $M(t_\eps)<\Delta$, and by continuity so do all grid points in a neighborhood of $t_\eps$. Hence $\hat{u}_n\le\tau_\Delta+\delta+2\eps$ with probability converging to one. Conversely, $\min_{t\in[0,\tau_\Delta-\eps]}M(t)>\Delta$ by continuity of $M$ and the definition of $\tau_\Delta$. By (P1) and (P3), no window with $t\le\tau_\Delta-\eps$ is certified with probability converging to one. \hfill$\square$

\paragraph{An auxiliary lemma.} The proof of Theorem~\ref{thm:seq_spending} for the spending thresholds relies on the following sandwich property of the estimated contact set.

\begin{lemma}[Estimated contact sets] \label{lem:seq_sandwich}
	Under the assumptions of Theorem~\ref{thm:seq_spending} and Assumption~\ref{assump:seq_contact}, with probability converging to one,
	\begin{equation*}
		\Ec(\phi_n/2)\subset\hat\Ec(\phi_n)\subset\Ec(2\phi_n).
	\end{equation*}
\end{lemma}

\noindent\textit{Proof.} By (P1) and $\sqrt{|\log h_n|}=o(r_n\phi_n)$, we have $\eps_n\le\phi_n/2$ with probability converging to one. On this event, $\big||\hat d_n(s)|-|d(s)|\big|\le\phi_n/2$ and $|\hat M_n(t)-M(t)|\le\phi_n/2$. Hence $\Pc(\phi_n/2)\cap[\gamma_n,1]\subset\hat\Pc(\phi_n)\subset\Pc(2\phi_n)$ and $\Wc(\phi_n/2)\cap[\gamma_n,1-\delta]\subset\hat\Wc(\phi_n)\subset\Wc(2\phi_n)$. The upper inclusion $\hat\Ec(\phi_n)\subset\Ec(2\phi_n)$ follows. The lower inclusion additionally requires $s,t\ge\gamma_n$, since the plug-in versions are restricted to $[\gamma_n,1]$. Let $s\in\Ec(\phi_n/2)$, and let $t\in\Wc(\phi_n/2)$ with $t\le s\le t+\delta$. Since $\Ec(\phi_n/2)\subset\Ec(\phi_0)$ for all large $n$, Assumption~\ref{assump:seq_contact} yields $s\ge\eta+\delta$, and hence $t\ge\eta\ge\gamma_n$. Thus, $s\in\hat{\Pc}(\phi_n)$ and $t\in\hat{\Wc}(\phi_n)$, that is, $s\in\hat{\Ec}(\phi_n)$. \hfill$\square$

\paragraph{Proof of Theorem~\ref{thm:seq_spending}.}
If $d_\infty>\Delta$, then by (P1), $\hat M_n(t)\ge d_\infty-o_\pr(1)>\Delta+\phi_n$ uniformly in $t$. Thus $\hat\Wc(\phi_n)=\emptyset$ and no window is certified, with probability converging to one. In the following, let $d_\infty\le\Delta$ and write $A_n^-=\Ec(\phi_n/2)$.

\textit{Step 1 (localization).} By (P1), $\eps_n \le \phi_n/2$ with probability converging to one, and we argue on this event. Let $t\in\hat{\Cc}_{n,F}$ with $M(t)\ge\Delta$, and let $s\in[t,t+\delta]$ with $|d(s)|\ge\Delta$. Since $t\in\hat{\Wc}(\phi_n)$, we have $\Delta-\phi_n/2\le|\hat d_n(s)|\le\hat M_n(t)\le\Delta+\phi_n$, so that $s\in\hat{\Pc}(\phi_n)$ is checked. By the definition of $\hat{\Cc}_{n,F}$, $\hat T_n(s)< -c_n(s)\le 0$, hence $|\hat d_n(s)|<\Delta$, and $Z_n(s)<-c_n(s)$ by (P3). For $s=s_t$ as in (P3), we obtain $M(t) = |d(s_t)| \le \Delta + \eps_n \le \Delta + \phi_n/2$, such that $s_t\in A_n^-$.

\emph{Step 2 (covering thresholds).} Let $c_n(s)=\tilde c_n$. By Step~1, a false certification requires $Z_n(s)<-\tilde c_n$ for all $s\in R \cap [t,t+\delta]$, where $R = \{s\in[\gamma_n,1]: |d(s)|\ge\Delta\}$, as for Procedure~1. Hence, the proof of Theorem~\ref{thm:seq_conservative} yields (i) and (ii).

\textit{Step 3 (deterministic spending thresholds).} In Steps~3 and~4, let $c_n(s)=\gamma_F(V_n(s))$, and let Assumption~\ref{assump:seq_contact} hold. Let $\bar A_n^-$ be obtained from $A_n^-$ by adding all gaps of exposure less than one. Since the remaining gaps have exposure at least one, $\bar A_n^-$ has $L=\Oc(h_n^{-1})$ components $[a_k^-,b_k^-]$, $k=1,\dots,L$. Let $V_n^-$, $v_k^-$ and $c_n^-$ denote the clock, its values before the starts and the thresholds \eqref{eq:seq_thresholds}, computed from $\bar A_n^-$, such that $V_n^-$ increases by one at each start $a_k^-$. By Lemma~\ref{lem:seq_sandwich}, $A_n^-\subset\hat\Ec(\phi_n)$ with probability converging to one. Let $G$ be a gap of $A_n^-$, that is, a bounded component of $\R\setminus A_n^-$. On $G$, $V_n$ increases by the exposure of $\hat\Ec(\phi_n)\cap G$ and by at least $\min\{1,W_n(g)\}$ at the end of each gap $g$ of $\hat\Ec(\phi_n)$ in $G$, and these gaps cover $G\setminus\hat\Ec(\phi_n)$. As $x\mapsto\min\{1,x\}$ is subadditive, $V_n$ thus increases between the end points of $G$ by at least $\min\{1,W_n(G)\}$, which is the increase of $V_n^-$. On $A_n^-$, both clocks increase by the exposure, and $V_n\ge1=V_n^-$ at the first point of $A_n^-$. Hence, $V_n(s)\ge V_n^-(s)$ and, as $F'$ is nonincreasing, $c_n(s)\ge c_n^-(s)$ for all $s\in A_n^-$.

\textit{Step 4 (Rice bound and telescoping).} On each component of $\bar A_n^-$, we have $|d|>0$ for all large $n$, since $|d|\ge\Delta-\phi_n/2$ on $A_n^-$, $d$ is Lipschitz continuous and the added gaps have length less than $2\pi h_n/\Lambda$. Hence, the sign of $d$ is constant on each component, and $c_n^-$ is nondecreasing. By Steps 1 and 3, (P2) and Lemma~\ref{lem:seq_rice}, applied on the components of $\bar A_n^-\supset A_n^-$,
\begin{equation*}
	\pr\big(\exists t\in\hat\Cc_{n, F}: M(t)\ge\Delta\big) \le (1+o(1))\sum_{k=1}^{L}\bigg\{\bar\Phi\big(c_n^-(a_k^-)\big)+\frac{\Lambda}{2\pi h_n}\int_{a_k^-}^{b_k^-}e^{-c_n^-(s)^2/2}\diff s\bigg\}+o(1).
\end{equation*}
By \eqref{eq:seq_thresholds}, the concavity of $F$ and $\bar\Phi(x)\le e^{-x^2/2}/2$, we have $\bar\Phi(c_n^-(a_k^-))\le F'(v_k^-+1)/2\le F(v_k^-+1)-F(v_k^-)$ and $e^{-c_n^-(s)^2/2}\le F'(V_n^-(s))$. Moreover, $V_n^-$ increases on $[a_k^-,b_k^-]$ from $v_k^-+1$ with derivative $\Lambda/(2\pi h_n)$. Hence, the $k$-th summand is bounded by
\begin{equation*}
	F(v_k^-+1)-F(v_k^-)+F\big(V_n^-(b_k^-)\big)-F(v_k^-+1)=F(v_{k+1}^-)-F(v_k^-),
\end{equation*}
where $v_{L+1}^-=V_n^-(b_L^-)$. The sum telescopes to $F(v_{L+1}^-)\le\alpha$, which proves (i) for the spending thresholds. Assertion (ii) follows as in the proof of Theorem~\ref{thm:seq_conservative}.

\textit{Step 5 (consistency).} Let $M(t)<\Delta-\kappa$ for some $\kappa>0$. By (P1), $t\in\hat\Wc(\phi_n)$ and $[t,t+\delta]\cap\hat\Pc(\phi_n)=\emptyset$ with probability converging to one. Hence, $t$ is certified, irrespective of the thresholds. Windows with $M(t)\ge\Delta+\kappa$ do not belong to $\hat\Wc(\phi_n)$ with probability converging to one. Assertion (iii) then follows as in the proof of Theorem~\ref{thm:seq_conservative}. \hfill$\square$

\paragraph{Proof of Proposition~\ref{prop:seq_local}.}
Under $\mu_n$, the signal is $d_n=\lambda_n d$. Since $\lambda_n\to1$, the mean functions $\mu_n$ satisfy Assumption~\ref{assump:seq_signal} with constants that do not depend on $n$. The bias bounds in (P1) and (P2), including the bias of $\hat\sigma_n^2$ due to trends, only depend on these constants, and the stochastic part of $\hat d_n$ does not depend on the mean function. Hence, (P1)-(P3) hold for the observations generated by $\mu_n$, with $d$ replaced by $d_n$, and so does the proof of Theorem~\ref{thm:seq_conservative}~(i), that is, $\limsup_{n\to\infty}\pr\big(M^{(n)}(t)\ge\Delta \text{ for some } t\in\hat{\Cc}_n\big)\le\alpha$. Throughout the proof, $M$, $\Pc(\phi)$, $\Wc(\phi)$ and $\Ec(\phi)$ refer to $d$, whereas $M^{(n)}$, $\Pc^{(n)}(\phi)$, $\Wc^{(n)}(\phi)$ and $\Ec^{(n)}(\phi)$ denote the corresponding quantities for $d_n$. For $r>0$, let $U_r(\Ec)=\{s\in[0,1]:\dist(s,\Ec)\le r\}$ denote the $r$-neighborhood of $\Ec$. Since $|d_n|-\Delta=\lambda_n(|d|-\Delta)-\kappa_n/r_n$, $M^{(n)}=\lambda_nM$ and $\lambda_n\ge1/2$ for all large $n$, we have, for all $\phi>0$,
\begin{equation} \label{eq:seq_local_inclusion}
	\Pc^{(n)}(\phi)\subset\Pc(2\phi+2\kappa_n/r_n), \quad \Wc^{(n)}(\phi)\subset\Wc(2\phi+2\kappa_n/r_n), \quad \Ec^{(n)}(\phi)\subset\Ec(2\phi+2\kappa_n/r_n).
\end{equation}

\textit{Step 1 (geometry of $d$).} Since $d_\infty=\Delta$, every $t\in\Wc(0)$ satisfies $M(t)=\Delta$, and $|d|$ attains its maximum over $[t,t+\delta]$ only at points of $\Ec$. Since $d'$ does not vanish on $\Ec$, these points are end points of $[t,t+\delta]$, and $|d|<\Delta$ in the interior of the window. Hence, $\Wc(0)\subset\Ec\cup(\Ec-\delta)$ is finite, and $t\ge\eta$ for all $t\in\Wc(0)$, by Assumption~\ref{assump:seq_contact}. If $t\in\Wc(0)$ and $t<1-\delta$, both end points of $[t,t+\delta]$ belong to $\Ec$, since otherwise a small shift of the window would yield $M<\Delta$. For the same reason, the left end point belongs to $\Ec$ if $t=1-\delta$. Since $|d|$ is strictly decreasing at left end points and strictly increasing at right end points of these windows, every $x\in\Ec$ is an end point of exactly one window $[t,t+\delta]$ with $t\in\Wc(0)$, and $x$ belongs to no other such window. As $|d|$ grows linearly outside these windows near their end points in $\Ec$, the continuity of $M$ yields constants $c_0,\varpi>0$ such that
\begin{equation} \label{eq:seq_local_growth}
	M(t)\ge\Delta+c_0\min\{\dist(t,\Wc(0)),\varpi\}, \qquad t\in[0,1-\delta].
\end{equation}
Moreover, if $r=\dist(t,\Wc(0))\le\varpi$, the maximum of $|d|$ over $[t,t+\delta]$ is attained at an end point in $U_r(\Ec)$. Consequently, there is $C>0$ such that $\Ec(\phi)\subset U_{C\phi}(\Ec)$ for all small $\phi>0$.

\textit{Step 2 (bounded thresholds).} Let $0\le\kappa_n\le C_1r_n\phi_n$ for some $C_1>0$. This step does not use $\kappa_n\to\infty$ and also covers the boundary case $\kappa_n=0$. As in the proof of Lemma~\ref{lem:seq_sandwich}, $\hat\Ec(\phi_n)\subset\Ec^{(n)}(2\phi_n)$ with probability converging to one. By \eqref{eq:seq_local_inclusion} and Step~1, $\Ec^{(n)}(2\phi_n)\subset\Ec(C_2\phi_n)\subset U_{CC_2\phi_n}(\Ec)$ with $C_2=4+2C_1$. 
Hence, $\hat\Ec(\phi_n)\subset U_{CC_2\phi_n}(\Ec)$, which, for all large $n$, consists of $L=|\Ec|$ disjoint intervals of exposure $\Oc(\phi_n/h_n)=\Oc(1)$, on which $|d|\ge\Delta/2$. By (P1), $\hat d_n$ has a constant sign on each of these intervals, with probability converging to one. Then, every component of $\hat\Ec(\phi_n)$ that is not the first one in its interval increases the clock by at most the exposure of the preceding gap, which lies in the same interval. Thus, $V_n(s)\le L+W_n(U_{CC_2\phi_n}(\Ec))=L+\Oc(1)$ for all $s\in\hat\Ec(\phi_n)$. Since $F' > 0$ is nonincreasing, $\gamma_F$ is bounded on bounded sets. Hence, $\sup_{s\in\hat\Ec(\phi_n)}c_n(s)=\Oc_\pr(1)$.

\textit{Step 3 (proof of (i)).} For the covering thresholds, (i) follows from (iii), see Step~5, since Procedure~2 then certifies every window that Procedure~1 certifies. For the spending thresholds, let $t^*\in\Wc(0)$. Since $t^*\ge\eta$, there is $t_n\in\Tc_n$ with $|t_n-t^*|\le1/n$ for all large $n$. Then $M^{(n)}(t_n)\le\lambda_n(\Delta+L_d/n)\le\Delta-\kappa_n/r_n+L_d/n$ and, by (P1), $t_n\in\hat\Wc(\phi_n)$ with probability converging to one. We show that $t_n$ is certified with probability converging to one, which implies $\pr(\hat u_{n,F}\le1)\to1$. Passing to subsequences, we may assume that either $\kappa_n \ge 3 r_n \phi_n$ for all $n$ or $\kappa_n < 3 r_n \phi_n$ for all $n$. If $\kappa_n \ge 3 r_n \phi_n$, then $|\hat d_n(s)|\le M^{(n)}(t_n)+\eps_n<\Delta-\phi_n$ for all $s\in[t_n,t_n+\delta]$, with probability converging to one. Hence, $[t_n,t_n+\delta] \cap \hat\Pc(\phi_n) = \emptyset$, and $t_n$ is certified irrespective of the thresholds. If $\kappa_n < 3 r_n \phi_n$, the thresholds are bounded in probability by Step~2 with $C_1=3$. Since $t_n\in\hat\Wc(\phi_n)$, the points $s\in[t_n,t_n+\delta]\cap\hat\Pc(\phi_n)$ belong to $\hat\Ec(\phi_n)\subset U_{10C\phi_n}(\Ec)$. As $W_n(U_{10C\phi_n}(\Ec))=\Oc(1)$, (P2) and Lemma~\ref{lem:seq_rice}, applied to $X$ and $-X$, yield $\sup_{s\in U_{10C\phi_n}(\Ec)}r_n|\hat d_n(s)-d_n(s)|=\Oc_\pr(1)$. Consequently, uniformly in $s\in[t_n,t_n+\delta]\cap\hat\Pc(\phi_n)$,
\begin{equation*}
	\hat T_n(s)\le-\frac{\kappa_n}{\|K^*\|_2\sup_{s'}\hat\sigma_n(s')}+\Oc_\pr(1),
\end{equation*}
which is smaller than $-\sup_{s'\in\hat\Ec(\phi_n)}c_n(s')=-\Oc_\pr(1)$ with probability converging to one, since $\kappa_n\to\infty$. Thus, $t_n$ is certified with probability converging to one.

\textit{Step 4 (proof of (ii)).} Consider a window start $t\in\Tc_n$ that is certified by Procedure~1 with $\bar c_n$. If $M^{(n)}(t)\ge\Delta$, the certification is false, and such certifications occur with asymptotic probability at most $\alpha$, as shown above. Otherwise, $M(t) < \Delta / \lambda_n \le \Delta + 2\kappa_n/r_n$ for all large $n$. Let $\rho_n=2\kappa_n/(c_0r_n)$. By \eqref{eq:seq_local_growth}, $\dist(t,\Wc(0))\le\rho_n$, such that the maximum of $|d_n|=\lambda_n|d|$ over $[t,t+\delta]$ is attained at a point $s_t\in U_{\rho_n}(\Ec)$. Moreover, $|d_n(s_t)|=\lambda_nM(t)\ge\lambda_n\Delta=\Delta-\kappa_n/r_n$. Let $Z_n$ be defined with $d_n$ in place of $d$. As in (P3), certification of $t$ requires $\hat T_n(s_t)<-\bar c_n$, and hence, on the event in (P1),
\begin{equation*}
	Z_n(s_t)<-\bar c_n+\frac{\kappa_n}{\|K^*\|_2\hat\sigma_n(s_t)}\le-\bar c_n+(1-\eps)\,\bar c_n\,\frac{\min_{x\in\Ec}\sigma(x)}{\hat\sigma_n(s_t)}\le-\frac{\eps}{2}\,\bar c_n,
\end{equation*}
where the last inequality holds with probability converging to one, uniformly in $t$, by the uniform consistency of $\hat\sigma_n$ and the continuity of $\sigma$. Since $\kappa_n=\Oc(\bar c_n)=\Oc(\sqrt{|\log h_n|})=o(r_nh_n)$, we have $W_n(U_{\rho_n}(\Ec))=o(1)$. By (P2) and Lemma~\ref{lem:seq_rice}, applied on each of the $L$ components of $U_{\rho_n}(\Ec)$, on which the sign of $d_n$ is constant, the probability that $Z_n(s)<-\eps\bar c_n/2$ for some $s\in U_{\rho_n}(\Ec)$ is bounded by
\begin{equation*}
	(1+o(1))\Big\{L\,\bar\Phi(\eps\bar c_n/2)+W_n\big(U_{\rho_n}(\Ec)\big)\,e^{-\eps^2\bar c_n^2/8}\Big\}+o(1)\to0.
\end{equation*}
Hence, windows with $M^{(n)}(t)<\Delta$ are certified with probability converging to zero, which proves (ii). 

\emph{Step 5 (proof of (iii)).} Let $t^*\in\Wc(0)$ and $t_n\in\Tc_n$ with $|t_n-t^*| \le 1/n$, as in Step~3, and let $Z_n$ be defined with $d_n$ in place of $d$, as in Step~4. By Step~1, $|d| < \Delta$ in the interior of $[t^*, t^*+\delta]$, and $|d|$ decreases linearly from those end points of this window that belong to $\Ec$. Hence, there are $c_1, \varpi_1 > 0$ such that $|d(s)| \le \Delta - c_1 \min\{\dist(s, \Ec), \varpi_1\}$ for all $s\in[t^*, t^*+\delta]$. As $|\hat d_n(s)| \le |d_n(s)| + \|K^*\|_2 \hat\sigma_n(s) |Z_n(s)|/r_n$, $|t_n-t^*|\le 1/n$ and $\lambda_n \ge 1/2$, we obtain, uniformly in $s\in[t_n, t_n+\delta]$,
\begin{equation*}
	\hat T_n(s) \le - \frac{\kappa_n + r_n c_1 \min\{\dist(s,\Ec), \varpi_1\}/2 }{\|K^*\|_2\sup_{s'}\hat\sigma_n(s')} + |Z_n(s)|+o_\pr(1).
\end{equation*}
As in Step~3, (P2) and Lemma~\ref{lem:seq_rice} yield $\sup_{s\in U_{\phi_n}(\Ec)}|Z_n(s)| = \Oc_\pr(1)$, since $W_n(U_{\phi_n}(\Ec))=\Oc(1)$, whereas the first term diverges to $-\infty$, since $\kappa_n\to\infty$. Outside $U_{\phi_n}(\Ec)$, the first term is at most $-r_n c_1 \phi_n / (2\|K^*\|_2 \sup_{s'} \hat\sigma_n(s'))$ for all large $n$, whereas $\sup_s|Z_n(s)| = \Oc_\pr(\sqrt{|\log h_n|}) = o_\pr(r_n\phi_n)$ by (P1). Hence, $\sup_{s\in[t_n,t_n+\delta]}\hat T_n(s)\to -\infty$ in probability. Since $\tilde c_n \le c_\delta$ is bounded, $t_n$ is certified by Procedure~1 with probability converging to one, which proves (iii). \hfill$\square$

\paragraph{Proof of Theorem~\ref{thm:seq_change}.}
(i) By Theorem~\ref{thm:seq_conservative} at level $\alpha_s$, the probability that some $t\in\hat{\Cc}_n$ satisfies $M(t)\ge\Delta$ is asymptotically bounded by $\alpha_s$. It remains to bound the probability that some certified change window $[t,t+\delta_c]$ satisfies $N(t)\le\Delta_c$ by $\alpha_c+o(1)$. For such a window, there is $s\in[t,t+\delta_c]$ with $|e(s)|\le\Delta_c$ and $\hat T_n^c(s)>c_n^c$.

In case (C1), $e=d$. If $|d(s)|<\Delta_c/2$, then $|\hat d_n(s)-d(s)|>\Delta_c/2$, which has probability converging to zero by (P1). Otherwise, $s\in R_c=\{u\in[\gamma_n,1]:\Delta_c/2\le|d(u)|\le\Delta_c\}$, and, as in (P3), $\hat T_n^c(s)\le Z_n(s)$ on the event in (P1). Hence $Z_n(s)>c_n^c$. Points of $R_c$ at which $d$ has different signs are at least $\Delta_c/L_d$ apart. By (P2), Lemma~\ref{lem:seq_sign} and Lemma~\ref{lem:seq_rice} for upcrossings, the probability of this event is bounded by $(1+o(1))(1+W_n^c([\gamma_n,1]))e^{-(c_n^c)^2/2}+o(1)=\alpha_c+o(1)$. If $c_n^c$ is replaced by $c = \min\{c_n^c, \bar\Phi^{-1}(\alpha_c/J_{\delta_c})\}$ with $c < c_n^c$, apply Lemma~\ref{lem:seq_covering} with $\delta_c$ in place of $\delta$, $C = \{u\in[\gamma_n,1]: |d(u)| \le \Delta_c\}$ and $\Tc=\{t\in\{i/n: i\in\N\} \cap [\gamma_n, 1-\delta_c]: N(t) \le \Delta_c\}$, which contains all change windows that can be certified falsely. A false alarm then requires $\hat T_n^c(p_k)>c$ for one of the $J\le J_{\delta_c}$ points $p_k$. If $|d(p_k)|<\Delta_c/2$, this has probability converging to zero by (P1), and otherwise it requires $Z_n(p_k)>c$, as above. By (P2), the probability of a false alarm is therefore at most $J_{\delta_c} \bar\Phi(c) + o(1) = \alpha_c+o(1)$.

In case (C2), let $b=b(\hat{t}_n)$, and let $B_n=\sup_{t\in\Tc_n}|\hat b_n(t)-b(t)|$, where $\hat b_n(t)$ denotes the average over the window $[t,t+\delta]$. By the strong approximation of the partial sums underlying (P2) and Lipschitz continuity of $\mu$, we have $B_n=\Oc_\pr(n^{-1/2})$, and hence $r_n^cB_n=\Oc_\pr(h_n^{1/2})=o_\pr(|\log h_n|^{-1/2})$. Since the baseline window with start $\hat{t}_n$ is data-dependent, this uniform bound is required. If a change window is certified falsely, there is $s$ with $|\mu(s)-b|\le\Delta_c$ and $\hat T_n^c(s)>c_n^c$, and the triangle inequality yields
\begin{align*}
	\frac{r_n^c|\hat\beta_0(s)-\mu(s)|}{\|K_0^*\|_2\hat\sigma_n(s)} & \ge \frac{r_n^c\big(|\hat\beta_0(s)-\hat b_n|-|\hat b_n-b|-|\mu(s)-b|\big)}{\|K_0^*\|_2\hat\sigma_n(s)} \\
	& > c_n^c-\frac{r_n^cB_n}{\|K_0^*\|_2\inf_{s}\hat\sigma_n(s)} = c_n^c-o_\pr\big(|\log h_n|^{-1/2}\big).
\end{align*}
The baseline enters the original event twice, through the estimated change signal and through the location of the false alarm, where $|\mu(s)-b|\le\Delta_c$. The resulting event involves neither. It only states that the studentized error of $\hat\beta_0$ exceeds $c_n^c-o_\pr(|\log h_n|^{-1/2})$ in absolute value somewhere on $[\gamma_n,1]$, so that no conditioning on the stability phase is required. Since the sign of $\mu(s)-b$ depends on the random baseline, both tails have to be controlled. By (P2) for the level estimator and Lemma~\ref{lem:seq_rice} for both tails, the probability of this event is bounded by $(1+o(1))\,2\{1+W_n^c([\gamma_n,1])\}e^{-(c_n^c)^2/2}+o(1)=\alpha_c+o(1)$.

(ii) Let $N(t)>\Delta_c+\kappa$ for some $\kappa>0$. By (P1), and in case (C2) since $\hat b_n\convp b(u_0-\delta)$ by $\hat{t}_n\convp u_0-\delta$ and continuity of $b$, we have $\inf_{s \in [t,t+\delta_c]} \hat T_n^c(s) \ge  r_n^c \{\kappa-o_\pr(1)\} / (\|K^{*c}\|_2 \sup_s\hat\sigma_n(s))>c_n^c$ with probability converging to one. If $N(t)>\Delta_c$ for some $t\ge u_0$, continuity of $N$ yields such windows with $t>u_0$, which are monitored with probability converging to one, since $\hat{u}_n\convp u_0$.

(iii) Windows starting in $[v_0,v_0+\eps]$ are certified with probability converging to one, as in the proof of Theorem~\ref{thm:seq_conservative}. Conversely, $\max_{t\in[u_0,v_0-\eps]}N(t)<\Delta_c$ by continuity of $N$ and the definition of $v_0$, and continuity extends this bound to a neighborhood of $u_0$. Hence, by (P1), no window $t\in[\hat{u}_n,v_0-\eps]$ is certified with probability converging to one. \hfill$\square$

\section{Additional Simulation Results} \label{app:appendix_empirical_results}

This section complements the simulation study in Section~\ref{subsec:simulation}. Table~\ref{tab:sim_baseline} reports the certification rates in the baseline setting, which are displayed in the top row of Figure~\ref{fig:sim_baseline}. Table~\ref{tab:sim_ablation_errors} extends Table~\ref{tab:sim_ablation} to AR(1) and MA(1) errors and to the minimal duration $\delta=0.1$. Table~\ref{tab:sim_simulated} compares the calibrations of Procedures~1 and~2 for $n=1000$ and $n=5000$. Table~\ref{tab:sim_errors} reports the rates of false certifications and false alarms for all settings of Tables~\ref{tab:sim_ablation} and~\ref{tab:sim_ablation_errors}. To keep it compact, it shows for each design only the highest rate among the tolerances under the alternative in these tables.

\begin{table}[htbp]
	\centering
	\small
	\setlength{\tabcolsep}{4pt}
	\caption{Certification rates (in \%) in the baseline setting, see Figure~\ref{fig:sim_baseline}. Null hypothesis marked by $\dagger$.}
	\label{tab:sim_baseline}
	\begin{tabular}{lcccccccc}
		\toprule
		& \multicolumn{2}{c}{$n=500$} & \multicolumn{2}{c}{$n=1000$} & \multicolumn{2}{c}{$n=2000$} & \multicolumn{2}{c}{$n=5000$} \\
		\cmidrule(lr){2-3}\cmidrule(lr){4-5}\cmidrule(lr){6-7}\cmidrule(lr){8-9}
		$\Delta$ & P1 & P2 & P1 & P2 & P1 & P2 & P1 & P2 \\
		\midrule
		\multicolumn{9}{l}{\textit{(L1) V-shape}} \\
		1.00$^\dagger$ & 0.0 & 0.0 & 0.0 & 0.0 & 0.0 & 0.0 & 0.0 & 0.0 \\
		1.05 & 9.9 & 9.9 & 22.7 & 22.7 & 54.7 & 54.7 & 96.2 & 96.2 \\
		1.10 & 68.5 & 68.5 & 94.5 & 94.5 & 100.0 & 100.0 & 100.0 & 100.0 \\
		1.15 & 98.3 & 98.3 & 100.0 & 100.0 & 100.0 & 100.0 & 100.0 & 100.0 \\
		1.20 & 100.0 & 100.0 & 100.0 & 100.0 & 100.0 & 100.0 & 100.0 & 100.0 \\
		\addlinespace
		\multicolumn{9}{l}{\textit{(L2) settling}} \\
		0.02 & 0.0 & 0.0 & 0.0 & 0.0 & 0.0 & 0.0 & 0.0 & 1.7 \\
		0.03 & 0.0 & 0.0 & 0.0 & 0.1 & 0.0 & 1.3 & 0.0 & 29.0 \\
		0.04 & 0.0 & 0.2 & 0.0 & 1.9 & 0.0 & 13.9 & 0.1 & 76.8 \\
		0.05 & 0.0 & 0.6 & 0.0 & 7.7 & 0.0 & 42.5 & 18.9 & 96.6 \\
		0.06 & 0.0 & 2.7 & 0.0 & 22.4 & 1.2 & 73.7 & 83.0 & 100.0 \\
		0.08 & 0.2 & 16.0 & 4.6 & 64.0 & 61.6 & 98.6 & 100.0 & 100.0 \\
		0.10 & 6.2 & 43.3 & 48.1 & 92.8 & 99.3 & 100.0 & 100.0 & 100.0 \\
		0.12 & 33.1 & 73.2 & 94.0 & 99.5 & 100.0 & 100.0 & 100.0 & 100.0 \\
		0.15 & 88.9 & 96.8 & 100.0 & 100.0 & 100.0 & 100.0 & 100.0 & 100.0 \\
		0.20 & 100.0 & 100.0 & 100.0 & 100.0 & 100.0 & 100.0 & 100.0 & 100.0 \\
		\addlinespace
		\multicolumn{9}{l}{\textit{(L3) settling and change}} \\
		0.05 & 0.0 & 0.1 & 0.0 & 0.2 & 0.0 & 1.6 & 0.2 & 18.9 \\
		0.075 & 0.0 & 0.9 & 0.0 & 9.0 & 3.0 & 41.1 & 72.1 & 89.6 \\
		0.10 & 0.9 & 9.2 & 9.5 & 43.7 & 69.8 & 88.8 & 99.7 & 100.0 \\
		0.125 & 10.8 & 33.4 & 67.5 & 84.4 & 97.9 & 99.4 & 100.0 & 100.0 \\
		0.15 & 47.5 & 67.5 & 95.9 & 98.5 & 100.0 & 100.0 & 100.0 & 100.0 \\
		0.20 & 96.5 & 98.3 & 100.0 & 100.0 & 100.0 & 100.0 & 100.0 & 100.0 \\
		0.25 & 100.0 & 100.0 & 100.0 & 100.0 & 100.0 & 100.0 & 100.0 & 100.0 \\
		\addlinespace
		\multicolumn{9}{l}{\textit{(D1) settling}} \\
		1.00$^\dagger$ & 0.0 & 0.0 & 0.0 & 0.0 & 0.0 & 0.0 & 0.0 & 0.0 \\
		1.10 & 0.0 & 0.0 & 0.0 & 0.0 & 0.0 & 0.0 & 1.0 & 1.0 \\
		1.20 & 11.7 & 11.7 & 32.2 & 32.2 & 70.3 & 70.3 & 98.0 & 98.0 \\
		1.30 & 79.2 & 79.2 & 96.7 & 96.7 & 99.8 & 99.8 & 100.0 & 100.0 \\
		1.40 & 99.2 & 99.2 & 100.0 & 100.0 & 100.0 & 100.0 & 100.0 & 100.0 \\
		1.50 & 100.0 & 100.0 & 100.0 & 100.0 & 100.0 & 100.0 & 100.0 & 100.0 \\
		\addlinespace
		\multicolumn{9}{l}{\textit{(D2) saturation and change}} \\
		0.50$^\dagger$ & 0.0 & 0.0 & 0.0 & 0.0 & 0.0 & 0.0 & 0.0 & 0.0 \\
		0.60 & 2.6 & 2.6 & 8.4 & 8.4 & 19.9 & 19.9 & 47.9 & 47.9 \\
		0.70 & 52.6 & 52.6 & 79.8 & 79.8 & 95.8 & 95.8 & 99.7 & 99.7 \\
		0.80 & 93.9 & 93.9 & 99.4 & 99.4 & 100.0 & 100.0 & 100.0 & 100.0 \\
		0.90 & 99.6 & 99.6 & 100.0 & 100.0 & 100.0 & 100.0 & 100.0 & 100.0 \\
		1.00 & 100.0 & 100.0 & 100.0 & 100.0 & 100.0 & 100.0 & 100.0 & 100.0 \\
		\bottomrule
	\end{tabular}
\end{table}

\begin{table}[htb]
	\centering
	\footnotesize
	\setlength{\tabcolsep}{4pt}
	\caption{Certification rates (in \%) for $n=1000$ in the baseline setting and with AR(1) or MA(1) errors or $\delta=0.1$. Null hypothesis marked by $\dagger$.\vspace{-5pt}}
	\label{tab:sim_ablation_errors}
	\begin{tabular}{lcccccccc}
		\toprule
		& \multicolumn{2}{c}{baseline} & \multicolumn{2}{c}{AR(1)} & \multicolumn{2}{c}{MA(1)} & \multicolumn{2}{c}{$\delta=0.1$} \\
		\cmidrule(lr){2-3}\cmidrule(lr){4-5}\cmidrule(lr){6-7}\cmidrule(lr){8-9}
		$\Delta$ & P1 & P2 & P1 & P2 & P1 & P2 & P1 & P2 \\
		\midrule
		\multicolumn{9}{l}{\textit{(L1) V-shape}} \\
		1.00$^\dagger$ & 0.0 & 0.0 & 0.2 & 0.2 & 0.0 & 0.0 & 0.0 & 0.0 \\
		1.05 & 22.7 & 22.7 & 8.5 & 8.5 & 10.4 & 10.4 & 5.7 & 5.7 \\
		1.10 & 94.5 & 94.5 & 51.4 & 51.4 & 73.0 & 73.0 & 54.5 & 54.5 \\
		1.15 & 100.0 & 100.0 & 93.7 & 93.7 & 98.8 & 98.8 & 93.7 & 93.7 \\
		\addlinespace
		\multicolumn{9}{l}{\textit{(L2) settling}} \\
		0.06 & 0.0 & 22.4 & 0.0 & 0.6 & 0.0 & 2.8 & 0.0 & 5.9 \\
		0.08 & 4.6 & 64.0 & 0.0 & 4.3 & 0.0 & 22.5 & 0.0 & 35.6 \\
		0.10 & 48.1 & 92.8 & 0.1 & 20.8 & 1.8 & 56.3 & 4.9 & 73.6 \\
		0.12 & 94.0 & 99.5 & 1.5 & 46.9 & 23.7 & 84.9 & 28.9 & 95.3 \\
		\addlinespace
		\multicolumn{9}{l}{\textit{(L3) settling and change}} \\
		0.075 & 0.0 & 9.0 & 0.0 & 0.3 & 0.0 & 1.6 & 0.0 & 5.3 \\
		0.10 & 9.5 & 43.7 & 0.0 & 4.7 & 0.1 & 16.8 & 1.4 & 29.3 \\
		0.125 & 67.5 & 84.4 & 1.0 & 17.8 & 9.8 & 46.7 & 13.6 & 68.2 \\
		0.15 & 95.9 & 98.5 & 10.4 & 42.6 & 50.0 & 76.4 & 52.1 & 92.8 \\
		\addlinespace
		\multicolumn{9}{l}{\textit{(D1) settling}} \\
		1.00$^\dagger$ & 0.0 & 0.0 & 0.0 & 0.0 & 0.0 & 0.0 & 0.0 & 0.0 \\
		1.20 & 32.2 & 32.2 & 0.1 & 0.1 & 2.9 & 2.9 & 0.0 & 0.0 \\
		1.30 & 96.7 & 96.7 & 20.4 & 20.4 & 61.6 & 61.6 & 0.0 & 0.0 \\
		1.40 & 100.0 & 100.0 & 81.6 & 81.6 & 98.6 & 98.6 & 1.2 & 1.2 \\
		\addlinespace
		\multicolumn{9}{l}{\textit{(D2) saturation and change}} \\
		0.60 & 8.4 & 8.4 & 0.0 & 0.0 & 0.4 & 0.4 & 0.0 & 0.0 \\
		0.70 & 79.8 & 79.8 & 10.6 & 10.7 & 37.1 & 37.1 & 0.0 & 0.0 \\
		0.80 & 99.4 & 99.4 & 57.6 & 57.6 & 88.7 & 88.7 & 4.4 & 5.5 \\
		0.90 & 100.0 & 100.0 & 91.4 & 91.4 & 99.0 & 99.0 & 20.5 & 26.1 \\
		\bottomrule
	\end{tabular}
\end{table}

\begin{table}[htb]
	\centering
	\small
	\setlength{\tabcolsep}{4pt}
	\caption{Certification rates (in \%) in the baseline setting for different calibrations of Procedures~1 (P1) and~2 (P2), more specifically, the critical value $\bar c_n$ in \eqref{eq:seq_c_bar}, the simulated critical value of Remark~\ref{rem:seq_simulation} (sim.), $\tilde c_n$ in \eqref{eq:seq_c_n} and the spending thresholds $\gamma_F$ in \eqref{eq:seq_thresholds}. Null hypothesis marked by $\dagger$.}
	\label{tab:sim_simulated}
	\begin{tabular}{lcccccccccc}
		\toprule
		& \multicolumn{5}{c}{$n=1000$} & \multicolumn{5}{c}{$n=5000$} \\
		\cmidrule(lr){2-6}\cmidrule(lr){7-11}
		& \multicolumn{3}{c}{P1} & \multicolumn{2}{c}{P2} & \multicolumn{3}{c}{P1} & \multicolumn{2}{c}{P2} \\
		\cmidrule(lr){2-4}\cmidrule(lr){5-6}\cmidrule(lr){7-9}\cmidrule(lr){10-11}
		$\Delta$ & $\bar c_n$ & sim. & $\tilde c_n$ & $\gamma_F$ & $\tilde c_n$ & $\bar c_n$ & sim. & $\tilde c_n$ & $\gamma_F$ & $\tilde c_n$ \\
		\midrule
		\multicolumn{11}{l}{\textit{(L1) V-shape}} \\
		1.00$^\dagger$ & 0.0 & 0.0 & 0.0 & 0.0 & 0.0 & 0.0 & 0.0 & 0.0 & 0.0 & 0.0 \\
		1.05 & 5.1 & 5.5 & 22.7 & 5.1 & 22.7 & 71.6 & 73.4 & 96.2 & 75.4 & 96.2 \\
		1.10 & 76.6 & 77.2 & 94.5 & 75.1 & 94.5 & 100.0 & 100.0 & 100.0 & 100.0 & 100.0 \\
		1.15 & 99.5 & 99.5 & 100.0 & 99.5 & 100.0 & 100.0 & 100.0 & 100.0 & 100.0 & 100.0 \\
		\addlinespace
		\multicolumn{11}{l}{\textit{(L2) settling}} \\
		0.06 & 0.0 & 0.0 & 0.0 & 22.4 & 22.4 & 15.1 & 17.3 & 83.0 & 100.0 & 100.0 \\
		0.08 & 0.2 & 0.2 & 4.6 & 63.6 & 64.0 & 98.9 & 99.0 & 100.0 & 100.0 & 100.0 \\
		0.10 & 7.5 & 7.9 & 48.1 & 91.7 & 92.8 & 100.0 & 100.0 & 100.0 & 100.0 & 100.0 \\
		0.12 & 50.3 & 51.8 & 94.0 & 99.2 & 99.5 & 100.0 & 100.0 & 100.0 & 100.0 & 100.0 \\
		\addlinespace
		\multicolumn{11}{l}{\textit{(L3) settling and change}} \\
		0.075 & 0.0 & 0.0 & 0.0 & 9.0 & 9.0 & 22.8 & 25.1 & 72.1 & 89.0 & 89.6 \\
		0.10 & 0.6 & 0.7 & 9.5 & 41.4 & 43.7 & 96.5 & 96.7 & 99.7 & 99.9 & 100.0 \\
		0.125 & 19.5 & 21.8 & 67.5 & 78.2 & 84.4 & 100.0 & 100.0 & 100.0 & 100.0 & 100.0 \\
		0.15 & 73.0 & 75.2 & 95.9 & 95.4 & 98.5 & 100.0 & 100.0 & 100.0 & 100.0 & 100.0 \\
		\addlinespace
		\multicolumn{11}{l}{\textit{(D1) settling}} \\
		1.00$^\dagger$ & 0.0 & 0.0 & 0.0 & 0.0 & 0.0 & 0.0 & 0.0 & 0.0 & 0.0 & 0.0 \\
		1.20 & 4.6 & 4.9 & 32.2 & 0.7 & 32.2 & 79.1 & 81.6 & 98.0 & 53.9 & 98.0 \\
		1.30 & 80.6 & 81.1 & 96.7 & 57.1 & 96.7 & 100.0 & 100.0 & 100.0 & 99.9 & 100.0 \\
		1.40 & 99.8 & 99.8 & 100.0 & 98.3 & 100.0 & 100.0 & 100.0 & 100.0 & 100.0 & 100.0 \\
		\addlinespace
		\multicolumn{11}{l}{\textit{(D2) saturation and change}} \\
		0.60 & 1.0 & 1.2 & 8.4 & 0.5 & 8.4 & 10.2 & 11.3 & 47.9 & 7.4 & 47.9 \\
		0.70 & 48.6 & 50.8 & 79.8 & 36.0 & 79.8 & 96.9 & 97.2 & 99.7 & 94.2 & 99.7 \\
		0.80 & 95.8 & 96.5 & 99.4 & 90.7 & 99.4 & 100.0 & 100.0 & 100.0 & 100.0 & 100.0 \\
		0.90 & 99.9 & 99.9 & 100.0 & 99.7 & 100.0 & 100.0 & 100.0 & 100.0 & 100.0 & 100.0 \\
		\bottomrule
	\end{tabular}
\end{table}

\begin{table}[htbp]
	\centering
	\small
	\setlength{\tabcolsep}{4pt}
	\caption{False certification and false alarm rates (in \%) for $n=1000$. For each design, the table shows the highest rate among the tolerances under the alternative in Tables~\ref{tab:sim_ablation} and~\ref{tab:sim_ablation_errors}.}
	\label{tab:sim_errors}
	\begin{tabular}{llccccccc}
		\toprule
		& & \multicolumn{5}{c}{false certifications} & \multicolumn{2}{c}{false alarms} \\
		\cmidrule(lr){3-7}\cmidrule(lr){8-9}
		& & (L1) & (L2) & (L3) & (D1) & (D2) & (L3) & (D2) \\
		\midrule
		baseline & P1 & 0.9 & 0.0 & 0.0 & 0.0 & 16.2 & 0.6 & 0.0 \\
		& P2 & 0.9 & 0.0 & 0.1 & 0.0 & 16.2 & 0.6 & 0.0 \\
		\addlinespace
		loc.\ stat. & P1 & 0.9 & 0.0 & 0.0 & 0.0 & 11.7 & 0.3 & 0.0 \\
		& P2 & 0.9 & 0.0 & 0.0 & 0.0 & 11.7 & 0.3 & 0.0 \\
		\addlinespace
		increasing & P1 & 1.1 & 0.0 & 0.0 & 0.0 & 16.4 & 0.1 & 0.0 \\
		& P2 & 1.1 & 0.0 & 0.0 & 0.0 & 16.4 & 0.1 & 0.0 \\
		\addlinespace
		nonmonot. & P1 & 1.5 & 0.0 & 0.0 & 0.0 & 15.9 & 0.1 & 0.0 \\
		& P2 & 1.5 & 0.0 & 0.1 & 0.0 & 15.9 & 0.2 & 0.0 \\
		\addlinespace
		step & P1 & 0.8 & 0.0 & 0.1 & 0.0 & 5.3 & 0.4 & 0.0 \\
		& P2 & 0.8 & 0.0 & 0.1 & 0.0 & 5.3 & 0.4 & 0.0 \\
		\addlinespace
		AR(1) & P1 & 2.3 & 0.0 & 0.1 & 0.0 & 16.4 & 0.0 & 0.0 \\
		& P2 & 2.3 & 0.0 & 0.0 & 0.0 & 16.4 & 0.1 & 0.0 \\
		\addlinespace
		MA(1) & P1 & 1.8 & 0.0 & 0.1 & 0.0 & 20.2 & 0.3 & 0.0 \\
		& P2 & 1.8 & 0.0 & 0.2 & 0.0 & 20.2 & 0.2 & 0.0 \\
		\addlinespace
		$\delta=0.1$ & P1 & 0.1 & 0.0 & 0.0 & 0.0 & 1.7 & 0.0 & 0.0 \\
		& P2 & 0.1 & 0.0 & 0.0 & 0.0 & 2.5 & 0.0 & 0.0 \\
		\bottomrule
	\end{tabular}
\end{table}

\clearpage

\section{Batch Distillation with a Stricter Tolerance} \label{app:distillation}

Table~\ref{tab:distillation_appendix} reports the results of Section~\ref{subsec:application} for $\Delta=\Delta_c/4=0.25$\,K. The column then settles later, such that more starts of the operators are premature. Procedure~1 certifies considerably later than for $\Delta=0.5$\,K, since its confidence band takes up a larger share of the tolerance. Procedure~2 is less affected and still certifies before the operators in most experiments of the 1-butanol mixture. Premature certifications remain rare.

\begin{table}[htbp]
	\centering
	\small
	\caption{As Table~\ref{tab:distillation}, but for $\Delta=0.25$\,K.}
	\label{tab:distillation_appendix}
	\begin{tabular}{lccccc}
		\toprule
		& Decisions & Time & Earlier & Premature & Changes \\
		\midrule
		\multicolumn{6}{l}{\textit{1-butanol + 2-propanol + water}} \\
		Operators & 75 & 17.8 & -- & 14 & -- \\
		P1 & 69 & 20.8 & 25 & 0 & 20 \\
		P2 & 72 & 10.4 & 53 & 0 & 23 \\
		\addlinespace[2pt]
		\multicolumn{6}{l}{\textit{acetone + 1-butanol + methanol}} \\
		Operators & 21 & 9.3 & -- & 10 & -- \\
		P1 & 15 & 22.5 & 1 & 0 & 7 \\
		P2 & 19 & 15.3 & 4 & 1 & 12 \\
		\addlinespace[2pt]
		\multicolumn{6}{l}{\textit{ethanol + 2-propanol}} \\
		Operators & 4 & 29.2 & -- & 2 & -- \\
		P1 & 4 & 15.0 & 2 & 0 & 0 \\
		P2 & 4 & 12.7 & 2 & 0 & 0 \\
		\bottomrule
	\end{tabular}
\end{table}

\end{document}